\documentclass{aa}

\usepackage{graphicx}
\usepackage{amsmath}
\usepackage{amssymb}
\usepackage{xspace}
\usepackage{commath}
\usepackage{times}
\usepackage{bm} 
\usepackage{balance}
\usepackage{hyperref}
\usepackage{mathtools}
\usepackage{stmaryrd}
\usepackage{tabulary}
\usepackage{xcolor}
\usepackage{txfonts}
\usepackage{orcidlink}

\usepackage{booktabs}

\usepackage{afterpage}
\usepackage{multicol}
\newsavebox{\shortpagebox}

\makeatletter
\newcommand{\shortpage}[1]{\par
  \setbox\shortpagebox=\vbox{\strut #1\par}\afterpage{\onecolumn
    \begin{multicols}{2}
    \unvbox\AP@partial
    \end{multicols}}\unvbox\shortpagebox
\par}
\makeatother

\makeatletter
\AtBeginDocument{\renewcommand\makeLineNumber{}\let\linenumbers\relax
}
\makeatother

\hypersetup{dvips, colorlinks=true, linkcolor=blue, citecolor=blue, filecolor=blue, urlcolor=blue}

\usepackage{soul} \usepackage{xcolor}
\definecolor{aquamarine}{rgb}{0.5, 1.0, 0.83}

\newcommand\soutpars[1]{\let\helpcmd\sout\parhelp#1\par\relax\relax}

\defcitealias{Tep2022}{T22}

\usepackage{acronym}

\newcommand{\pycosmomf}{\texttt{PyCosmoMF}}

\newcommand{\p}{\partial}
\newcommand{\rd}{\mathrm{d}}
\newcommand{\sgn}{\mathrm{sgn}}
\newcommand{\eqdef}{\overset{\mathrm{def}}{=\joinrel=}}
\newcommand{\deltaD}{\delta_{\rm D}}
\newcommand{\Cov}{\mathrm{Cov}}
\newcommand{\erf}{\mathrm{erf}}
\newcommand{\erfc}{\mathrm{erfc}}

\newcommand{\bk}{\mathbf{k}}
\newcommand{\bx}{\mathbf{x}}

\newcommand{\sigmaz}{\sigma^{(z)}}

\newcommand{\Sz}{S^{(z)}}
\newcommand{\So}{S^{(0)}}
\newcommand{\Szp}{S^{\prime(z)}}
\newcommand{\Sop}{S^{\prime(0)}}
\newcommand{\deltaz}{\delta^{(z)}}
\newcommand{\deltao}{\delta^{(0)}}
\newcommand{\deltazp}{\delta^{\prime(z)}}
\newcommand{\deltaop}{\delta^{\prime(0)}}
\newcommand{\Bz}{B_z}
\newcommand{\Fz}{F^{(z)}}

\newcommand{\Tz}{T^{(z)}}
\newcommand{\fo}{f^{(0)}}
\newcommand{\fz}{f^{(z)}}

\providecommand{\Prob}{\mathbb{P}}                                   \providecommand{\Gk}{\mathcal{G}}                                    \providecommand{\GIB}{\mathcal{G}_{\mathrm{I}\to\mathrm{B}}}         \providecommand{\GBB}{\mathcal{G}_{\mathrm{B}\to\mathrm{B}}}         \providecommand{\Bd}{\dot{B}}                                        \providecommand{\Bdd}{\ddot{B}}                                      \providecommand{\Tay}{\mathcal{T}}

\begin{document}

\title{Conditional collapsed mass fractions for subgrid modelling}

 \authorrunning{K. Tep, D. Aubert, S. Mesquita}
 
  \author{
          Kerwann~Tep\inst{1}\thanks{Corresponding author: \href{mailto:kerwann.tep@astro.unistra.fr}{kerwann.tep@astro.unistra.fr}}\orcidlink{0009-0002-8012-4048} \and
          Dominique~Aubert\inst{1}\orcidlink{0000-0002-4966-8779} \and
          Samuel~Mesquita\inst{1,2}\orcidlink{0009-0000-7800-0922}  \and
          Pierre~Ocvirk\inst{1}\orcidlink{0000-0002-8488-504X}\and
          Olivier~Marchal\inst{1}\orcidlink{0000-0001-7461-8928}\and
          Mei~Palanque\inst{1}\orcidlink{0009-0002-5415-8586}
                    }
          
 \institute{
            Observatoire Astronomique de Strasbourg,  CNRS UMR 7550, 11 rue de l’Universit\'e, F-67000 Strasbourg, France  
            \and
            Université Grenoble Alpes, CNRS/IN2P3, LPSC, 53 avenue des Martyrs, F-38026 Grenoble, France 
        }

\abstract
{
{\bf Context}: Observations of the redshifted 21\,cm line are beginning to constrain
the models of the Cosmic Dawn and of the Epoch of Reionization.
Interpreting them requires simulating large cosmological volumes,
while the first galaxies form in haloes that are often too small to
be resolved. Subgrid models therefore rely on the conditional collapsed 
mass fraction, which describes the fraction of mass in haloes in a region of
given size and density. It is known analytically for the constant barrier
of spherical collapse, but has no exact closed-form expression for general moving barriers, such as the Sheth--Tormen barrier, which better reproduces the halo
abundances of $N$-body simulations. Solving for it numerically is
costly when it must be repeated for many environments and redshifts.

{\bf Aims}: We aim to provide a fast description of the conditional collapsed mass 
fraction for moving barriers, together with a public tool to compute
excursion set statistics.

{\bf Methods}: We review the excursion set theory for uncorrelated random walks and
derive the integral equation of the first-crossing distribution in
its regular Buonocore--Nobile--Ricciardi form. We then approximate
the Sheth--Tormen conditional collapsed fraction by a fitted quadrature.

{\bf Results}: We obtain an analytical approximation for the conditional collapsed mass 
fraction of the Sheth--Tormen moving barrier, involving only common functions. It reaches a maximum absolute error
of $3.0 \times 10^{-3}$ over a  physically relevant range of parameters, when compared with the
explicit numerical integration, while being about 11--12 times faster. We also provide a fit for $\sigma(R)$, the rms density fluctuation, for the parameters of {Planck2018} TT,TE,EE+lowE+lensing,
with a maximum absolute error of 0.02 for
$1\,\mathrm{ckpc} \leq R \leq 10\,\mathrm{cGpc}$. Finally, we provide a prescription to compute the halo accretion rate for the ST barrier. These results are
implemented in \pycosmomf, a public Python package that computes the mass functions in their unconditional and conditional forms (i.e., within a region of given size and density), solves the
first-crossing problem for more general barriers, and provides halo
formation statistics. It offers a practical basis for including moving
barriers in subgrid models of galaxy formation.}


\maketitle

\section{Introduction}
\label{sec:intro}

The redshifted 21\,cm line of neutral hydrogen is a promising probe of the Cosmic Dawn and of the Epoch of Reionization \citep[for a review, see][]{Furlanetto2006}. Interferometers such as LOFAR \citep{Patil2017,Mertens2020,Mertens2025}, the MWA \citep{Trott2020,Nunhokee2025}, HERA \citep{HERA2023}, and NenuFAR \citep{Munshi2024,Munshi2025} are placing increasingly informative upper limits on its power spectrum. Interpreting these data requires models that cover cosmological volumes while accounting for galaxies hosted by haloes far below their resolution limit. The abundance of such haloes in a region of given size and density, i.e., the conditional mass function (CMF), is therefore a key ingredient of subgrid star-formation models \citep{villanueva2021,meriot2023}.
 
The analytical description of halo abundances goes back to \citet{PS1974}. It was later recast in the excursion set formalism \citep{Bond1991}, in which the linear density smoothed on successively smaller scales follows a random walk, and the mass of a halo is set by the first crossing of a collapse barrier. This framework, often called extended Press--Schechter (EPS) theory, solves the cloud-in-cloud problem and yields conditional statistics, such as progenitor mass functions, merger rates, and halo bias \citep{Bower1991,Bond1991,Lacey1993,Mo1996}; see \citet{Zentner2007} for a review.
 
The constant barrier of spherical collapse does not accurately reproduce the halo abundances measured in $N$-body simulations. \citet{Sheth1999} proposed an improved fit to the unconditional mass function, which was subsequently interpreted in terms of ellipsoidal collapse \citep{Sheth2001}. The latter translates into a barrier that depends on the variance, usually called a moving barrier \citep{Sheth2002,Del_Popolo_2002}. The resulting Sheth--Tormen (ST) universal mass function -- also known as the unconditional mass function -- agrees much better with simulations than its Press--Schechter counterpart \citep{Jenkins2001}.
 
The conditional problem -- i.e., constrained to a region of given size and density -- is harder. Exact closed-form first-crossing distributions are available for constant and linear barriers \citep{Bond1991,Lacey1993,Sheth2002}, while the square-root barrier admits an exact series solution in terms of parabolic cylinder functions \citep{Breiman1967,Mahmood2005,Giocoli2007}. For a general moving barrier, the first-crossing distribution obeys an integral equation that can be solved numerically \citep{Zhang2006,Benson2012}. To avoid this cost, \citet{Sheth2002} proposed an approximation based on a truncated Taylor expansion of the barrier, although \citet{Zhang2008} showed that it becomes inaccurate for redshift steps. Other approaches rescale, correct or recalibrate the unconditional mass function \citep{Rubi_o_Mart_n_2008,Parkinson_2007}. In particular, \citet{Rubi_o_Mart_n_2008} provide an analytical fit to the cumulative CMF obtained with their prescription. Tests against $N$-body simulations show that the normalization of such rescaled CMFs requires care \citep{Tramonte_2017}.
 
In practice, many applications rely on the collapsed fraction, i.e., the fraction of the mass of a region that lies in haloes above a given mass. The semi-numerical code \texttt{21cmFAST} has used the EPS conditional expression, rescaled to match the mean ST collapsed fraction \citep{Mesinger2011}. A related hybrid prescription multiplies the EPS conditional mass function by the ratio of the unconditional ST and Press--Schechter ones \citep{Barkana_2004,Mesinger2016}. More recently, version 4 of \texttt{21cmFAST} introduced a stochastic source model in which discrete haloes below the cell mass are sampled from the ST conditional mass function and kept consistent across redshifts through merger trees \citep{Davies2025}. In radiative-hydrodynamics simulations with \texttt{Licorice}, both the EPS and the ST conditional forms are implemented as subgrid models \citep{meriot2023}. Beyond subgrid star formation, excursion set methods are used to describe the growth of \ion{H}{ii} regions \citep{Furlanetto2004,Zahn2007,Sobacchi_2014}, to generate halo fields \citep{Mesinger_2007}, to build merger trees \citep{Parkinson_2007,Neistein2008}, and to study halo formation times, merger rates, and creation rates \citep{Giocoli2007,Benson_2005,Moreno2009}. Since these calculations may require evaluating the collapsed fraction for a very large number of environments and redshifts, a prescription that is both fast and faithful to the underlying barrier is desirable.
 
In this work, we study the conditional first-crossing problem for moving barriers, with a focus on the collapsed fraction. Our contributions are the following. First, we give a unified derivation of the integral equation of the first-crossing distribution, written in the regular form of \citet{Buonocore_Nobile_Ricciardi_1987}. Second, we derive an analytical approximation of the conditional collapsed fraction for the ST barrier which requires no numerical integration.  Third, we provide a fitting formula for the rms density fluctuation $\sigma(R)$. Fourth, we obtain a approximation for computing the halo accretion rate for the ST barrier. Finally, we present \pycosmomf\footnote{\href{https://github.com/KerwannTEP/PyCosmoMF}{https://github.com/KerwannTEP/PyCosmoMF}.}, a public Python package that implements unconditional and conditional mass functions for several barriers, a numerical solver for arbitrary barriers, and halo formation statistics. It thereby complements tools such as \texttt{hmf} \citep{Murray2013}, which focuses on the unconditional mass function. Throughout, we assume random walks with uncorrelated steps, as obtained with a sharp-$k$ filter\footnote{However, we shall use the variance $\sigma^2(M,z)$ computed with a real-space top-hat filter \citep[see, e.g.,][]{Bond1991}.}.
 
This paper is organized as follows. Section~\ref{sec:cmf} reviews the excursion set theory and derives the integral equation. Section~\ref{sec:ST02} presents the ST approximation and our expression for the collapsed fraction. Section~\ref{s:pycosmomf} describes \pycosmomf, and Section~\ref{s:conclusions_perspectives} concludes. The appendices describe the density fluctuations (Appendix~\ref{app:sigma_R}), exact and fitted barrier models (Appendices~\ref{app:exact_barrier_models} and~\ref{app:fitted_mass_functions}), the numerical solver (Appendix~\ref{app:num_sol_BNR}), and halo formation (Appendix~\ref{app:halo_formation_app}).

The main results of this paper are given in boxed equations to facilitate the work of the reader: (i) the Volterra equation driving the first-crossing distribution is given by equation~\eqref{eq:volterra_2nd_fS}; (ii) the fit for the Sheth--Tormen conditional collapsed mass fraction is given by equation~\eqref{eq:fit_final}; (iii) the fit for the density fluctuation $\sigma(R)$ for the \citet{Planck2020} parameters is given by equation~\eqref{eq:fit_sigma}.

\section{Excursion set theory}
\label{sec:cmf}

In this section, we review the excursion set theory, its application to the collapse of haloes and derive a few key results. The reader may skim through this section and only take note of the main result, given in the boxed equation~\eqref{eq:volterra_2nd_fS}.

\subsection{Objectives}
\label{subsec:objectives}
 
Let us consider a spherical region of (comoving) radius $R_0$ around some (Lagrangian) position $\bx$, with mass $M_0$ and linear overdensity $\delta_0$ at redshift $z$. We wish to compute the fraction of the mass of this region that lies inside collapsed haloes of mass greater than $M$, $F^{(z)}(M|M_0,\delta_0)$, with $M<M_0$. 

We let $\sigmaz=\sigma(M,z)$ be the rms linear density fluctuation   smoothed on the mass scale $M$, and $\Sz=\sigma^2(M,z)$ its variance. $\Sz$ is a decreasing function of $M$. 
Similarly, we can set  $\sigmaz_0=\sigma(M_0,z)$ and $\Sz_0=\sigma(M_0,z)^2$, so that the condition $M<M_0$ is equivalent to $\Sz>\Sz_0$ at redshift $z$. Here, we use the superscript $(z)$ to indicate that the quantity is calculated at redshift $z$. 

A quantity written as a function of $M$  is the same quantity evaluated at $\Sz=S(M,z)$; for instance, $\Fz(M|M_0,\delta_0)\equiv \Fz\big(\Sz\,\big|\,\Sz_0,\deltaz_0\big)$, where $\deltaz=\delta(\Sz,z)=\delta(M,z)$ is the linear overdensity at mass scale $M$ and redshift $z$. The linear overdensity may be computed from the non-linear overdensity $\delta_{\rm NL}^{(z)}=(\rho^{(z)}-\overline{\rho})/\overline{\rho}$, where $\overline{\rho}$ is the mean comoving matter density of the Universe and $\rho^{(z)}$ is the comoving matter density at $\bx$ at redshift $z$, using the relation \citep{Mo1996,Sheth2002}
\begin{align}
\label{eq:deltaL_from_deltaNL}
\deltaz_0=\delta_{\rm c} - \frac{1.35}{(1+\delta_{\rm NL}^{(z)})^{2/3}} - \frac{1.12431}{(1+\delta_{\rm NL}^{(z)})^{1/2}}+\frac{0.78785}{(1+\delta_{\rm NL}^{(z)})^{0.58661}} ,
\end{align}
where $\delta_{\rm c}=1.68647$ is the critical overdensity for spherical collapse.
 
Each Lagrangian point of the region defines a trajectory $\Sz\mapsto\deltaz(\Sz)$, obtained by smoothing the overdensity field on smaller and smaller scales (Section~\ref{subsec:traj_stat}). Let $B(\Sz)$ be the overdensity threshold for collapse\footnote{$B(\Sz)=\delta_{\rm c}$ for a rigid (constant) barrier, with $\delta_{\rm c}\simeq1.686$ for spherical collapse.}. We assume $\deltaz_0<B(\Sz_0)$, since otherwise the whole region is already collapsed on the scale $M_0$. The point belongs to a halo of mass greater than $M=M(\Sz)$ if its trajectory has crossed the barrier at some $\Szp\leq \Sz$. Since the mass is uniformly distributed in Lagrangian space, the mass fraction we are after equals the fraction of such trajectories\footnote{This quantity is also referred to as the conditional collapsed mass fraction in the literature and denoted as $f_{\rm coll}$.}:
\begin{align}
    \Fz(\Sz|\Sz_0,\deltaz_0) &= \Prob_{\Sz_0,\deltaz_0}\big[\Tz \leq \Sz\big] \notag\\
    &= \int_{\Sz_0}^{\Sz}\hspace{-3mm} \rd \Szp\,\fz(\Szp|\Sz_0,\deltaz_0),
\end{align}
where $\Prob_{\Sz_0,\deltaz_0}[\,\cdot\,]$ is the probability measure of the trajectories started at $\deltaz(\Sz_0)=\deltaz_0$ (defined in Section~\ref{subsec:traj_stat}), $\Tz=\inf\{\Szp\geq \Sz_0 : \deltaz(\Szp)\geq B(\Szp)\}$ is the ``time'' (i.e., the variance) of first crossing, and $\fz(\,\cdot\,|\Sz_0,\deltaz_0)$ is its probability density at redshift $z$, so that $\fz=\p \Fz/\p \Sz$.
 
Note that a trajectory that crossed the barrier at $\Szp<\Sz$ belongs to a halo of mass $M(\Szp)>M(\Sz)$, even if it fell back below $B(\Sz)$ at $\Sz$. We are only interested in whether or not a crossing happened before $\Sz$ (first-crossing, or ``cloud-in-cloud'', prescription).
 
The \emph{unconditional} quantities are obtained by taking the region to be the whole Universe, i.e., $M_0\to\infty$, which corresponds to $(\Sz_0,\deltaz_0)\to(0,0)$. We denote $\fz(\Sz)\equiv \fz(\Sz|0,0)$ and $\Fz(\Sz)\equiv \Fz(\Sz|0,0)$. Throughout this section, $\fz(\Sz)$ and $\Fz(\Sz)$ without conditioning always mean these unconditional quantities.

There are two conventions that are commonly used for the excursion set formalism. The first one is to consider trajectories at redshift $z$ and define the first-crossing distribution $\fz(\Sz|\Sz_0,\deltaz_0)$ with respect to the variance $\Sz$ at that redshift (redshift-$z$ density convention). The second convention is to extrapolate the linear overdensity field to redshift $z=0$ and define the first-crossing distribution with respect to the variance at $z=0$ (present-day density convention). 

 We shall use the first convention throughout this work, and we refer to Appendix~\ref{app:excursion_set_conventions} for a discussion of the relation between the two conventions. We will drop the $(z)$ superscript in our notation in the rest of the main text, unless we explicitly indicate otherwise.

\subsection{Physical mass functions}
\label{subsec:physical_interpretation}
 
Physically, $F(M|M_0,\delta_0)$ is the mass fraction in collapsed objects with masses greater than $M$ in a region of mass $M_0$ and linear overdensity $\delta_0$. Similarly, $f(S|S_0,\delta_0) \rd S$ is the mass fraction in collapsed objects with variance in $[S,S+\rd S]$ in that region.
 
We can also define the conditional mass function (CMF) of dark haloes, $\rd n/\rd M\,(M|M_0,\delta_0)$, such that $\big(\rd n(M|M_0,\delta_0)/\rd M\big)\,\rd M$ is the comoving (Lagrangian) number density of haloes with mass in $[M,M+\rd M]$ in a region of mass $M_0$ and linear overdensity $\delta_0$. 
The mass per unit comoving volume contained in these haloes is $M\,(\rd n/\rd M)\,\rd M$, and the total mass per unit comoving volume is the mean comoving matter density of the Universe\footnote{We used the value of {Planck2018} TT,TE,EE+lowE+lensing \citep{Planck2020} to compute the numerical value. We refer to Table~\ref{tab:parameters_planck} for the specific values used.} $\overline{\rho}$:
\begin{align}
    \overline{\rho} = \frac{3 H_0^2 \Omega_{\rm m}}{8 \pi G}=3.97\,\times 10^{10}\, M_{\odot}\cdot \mathrm{cMpc}^{-3}.
\end{align}
This mass fraction is also, by definition, the fraction of trajectories whose first crossing lies in $[S,S+\rd S]$, hence
\begin{align}
   & \frac{M}{\overline{\rho}}\,\frac{\rd n}{\rd M}\,\rd M = f(S|S_0,\delta_0)\,\rd S
   \notag\\
   \Longleftrightarrow\quad & \frac{\rd n}{\rd M}(M|M_0,\delta_0)=\frac{\overline{\rho}}{M}\left|\frac{\rd S}{\rd M}\right|f(S|S_0,\delta_0)
    =-\frac{\overline{\rho}}{M}\frac{\partial F}{\partial M},
\end{align}
with $S=S(M)$. The corresponding \emph{cumulative} number density of haloes with mass above $M$ is $n(>M|M_0,\delta_0)=\int_M^{M_0}\rd M'\,(\rd n/\rd M')(M'|M_0,\delta_0)$. The normalization reads
\begin{align}
   & \int_M^{M_0} \hspace{-3mm}\rd M'\, M' \frac{\rd n}{\rd M'}(M'|M_0,\delta_0)
    = \overline{\rho} \int_M^{M_0} \hspace{-3mm} \rd M'  \left|\frac{\rd S}{\rd M'}\right| f(S(M')|S_0,\delta_0)\notag\\
   & = \overline{\rho} \int_{S_0}^{S}\hspace{-3mm} \rd S'\,f(S'|S_0,\delta_0)
    = \overline{\rho}\, F(M|M_0,\delta_0),
\end{align}
that is, the mass contained in haloes of mass above $M$, divided by the total comoving mass density $\overline{\rho}$, is $F(M|M_0,\delta_0)$. In the unconditional limit $M_0\to\infty$, this becomes the usual unconditional halo mass function (HMF)
\begin{align}
    \label{eq:unconditional_mass_function}
    \frac{\rd n}{\rd M}=\frac{\overline{\rho}}{M}\left|\frac{\rd S}{\rd M}\right|\,f(S).
\end{align}

\subsection{Statistics of $\delta(S)$}
\label{subsec:delta_stat}
 
The linear overdensity field $\delta(\bx)$ is a random Gaussian field, as predicted by standard inflation. Its Fourier modes $\delta_{\bk}$ are therefore Gaussian variables with zero mean, whose statistics are described by the power spectrum $P(k)$:
\begin{align}
    \langle \delta_{\bk} \delta_{\bk'} ^{*}\rangle = (2 \pi)^3 \deltaD(\bk-\bk')P(k).
\end{align}
The modes $\delta_{\bk}$ are therefore uncorrelated (and, being Gaussian, independent, up to the reality condition $\delta_{-\bk}=\delta_{\bk}^*$).
 
Let us consider a (Lagrangian) position $\bx$. We smooth the field over a volume of typical size $R$ with a filter $W$:
\begin{align}
    \delta(R) = \int\hspace{-1mm} \frac{\rd^3 \bk}{(2\pi)^3} W(k R)\, \delta_{\bk}\, e^{i \bk \cdot \bx}.
\end{align}
It follows that $\delta(R)$ is a Gaussian random variable, as a linear combination of Gaussian variables, with zero mean and variance
\begin{align}
    S=\sigma^2(R)=\int\hspace{-1mm} \frac{\rd^3 \bk}{(2\pi)^3} P(k)\, W^2(kR).
\end{align}
The trajectory $S\mapsto\delta(S)$ is therefore the value of $\delta(\bx)$ evaluated for a succession of decreasing smoothing scales $R$, i.e., for increasing values of $S$.
 
\subsection{Statistics of the trajectory $S\mapsto \delta(S)$}
\label{subsec:traj_stat}
 
We consider a sharp-$k$ filter, i.e., $W=\Theta(k_{S}-k)$, which keeps all the Fourier modes with $k<k_S$\footnote{In practice, $S(M)$ is computed from the power spectrum \citep[e.g., from \texttt{CAMB}, see][]{Lewis2000} with a real-space top-hat window, which differs from the sharp-$k$ filter. For a top-hat filter the increments of $\delta(S)$ are correlated and the process is not Markovian. Describing the trajectories with a sharp-$k$ filter is the approximation that makes the increments uncorrelated, and it is the one used in the rest of this work.}. Therefore,
\begin{align}
    \delta(S) = \int_{k<k_S}\hspace{-1mm} \frac{\rd^3 \bk}{(2\pi)^3}\,\delta_{\bk}\, e^{i \bk \cdot \bx}.
\end{align}
If the trajectory goes from $S_1$ to $S_2>S_1$, only the modes in the shell $k_{S_1}<k<k_{S_2}$ are involved:
\begin{align}
    \delta(S_2)-\delta(S_1) = \int_{k_{S_1}<k<k_{S_2}} \frac{\rd^3 \bk}{(2\pi)^3}\,\delta_{\bk}\, e^{i \bk \cdot \bx}.
\end{align}
Therefore, the increments are Gaussian variables with zero mean and variance $S_2-S_1$, and they are independent of the past trajectory because the Fourier modes are independent. In particular, for $S<S'$,
\begin{align}
    \langle \delta(S) \delta(S')\rangle = S = \min(S,S'),
\end{align}
hence $\Cov[\delta(S),\delta(S')-\delta(S)]=S-S=0$.
 
Now, a process with independent, centred, Gaussian increments whose variance equals the ``duration'' $\Delta S$, with initial condition $\delta(0)=0$, is a Brownian motion (Wiener process) with ``time'' variable $S$. For $S>S'$, its increment is $\delta(S)-\delta(S')\sim\mathcal{N}(0,S-S')$. We denote by $\Prob_{S_0,\delta_0}[\,\cdot\,]$ the probability measure of the trajectories started at $\delta(S_0)=\delta_0$, and we define the \emph{free transition density} (also called free propagator or heat kernel), i.e., the probability density in $\delta$ of $\delta(S)$ given $\delta(S')=\delta'$:
\begin{align}
    \label{eq:transition}
    \Gk(\delta,S|\delta',S') = \frac{1}{\sqrt{2\pi(S-S')}} \exp \bigg[-\frac{(\delta-\delta')^2}{2(S-S')}\bigg].
\end{align}
Here ``free'' means that no barrier is present: $\Gk$ is normalized, $\int\rd\delta\,\Gk(\delta,S|\delta',S')=1$, and it is a probability density with respect to $\delta$, not a probability.
 
To go from $S$ to $S+\rd S$, we compose the propagators (Chapman--Kolmogorov relation), the last one being a Gaussian of variance $\rd S$ in $\delta-\delta'$:
\begin{align}
    \Gk(\delta,S\!+\!\rd S|\delta_0,S_0) \!=\! \int\hspace{-1mm} \rd \delta'\,  \Gk(\delta',S|\delta_0,S_0)\, \Gk(\delta,S\!+\!\rd S|\delta',S).\!
\end{align}
Expanding $\Gk(\delta',S|\delta_0,S_0)$ at second order around $\delta$ and using $\langle\delta'-\delta\rangle=0$, $\langle(\delta'-\delta)^2\rangle=\rd S$, we obtain
\begin{align}
     \Gk(\delta,S+\rd S|\delta_0,S_0) \!\simeq\!  \Gk(\delta,S|\delta_0,S_0) \!+\! \frac{1}{2} \frac{\p^2  \Gk}{\p \delta^2}(\delta,S|\delta_0,S_0)\, \rd S,
\end{align}
which yields the diffusion equation
\begin{align}
    \label{eq:diffusion}
    \frac{\p \Gk}{\p S} = \frac{1}{2} \frac{\p^2 \Gk}{\p \delta^2}
    \quad;\quad
    \Gk(\delta,S_0|\delta_0,S_0)=\deltaD(\delta-\delta_0).
\end{align}
Since the increments are independent, the trajectory has the Markov property: its future after $S_0$ depends only on $\delta(S_0)=\delta_0$, and its past has no impact on it. Moreover, the increments are stationary: their law depends on $\Delta S$ only, and not on $S$ or $\delta$. These two properties allow us to restart the trajectory at the origin by defining, for an elapsed variance $\tau\geq0$,
\begin{align}
   \tilde  \delta(\tau) = \delta(S_0+\tau)-\delta_0 ,
\end{align}
which is a Brownian motion starting at $0$, and for which the barrier becomes $\tilde{B}(\tau)=B(S_0+\tau)-\delta_0$. (Here the tilde denotes quantities expressed in the restarted frame; it is used for nothing else in this section.) For a rigid barrier, this is again a rigid barrier of height $\delta_{\rm c}-\delta_0$, so that the conditional problem follows from the unconditional one. For a moving barrier, the shifted barrier depends on $S_0$ and the problem is not translation-invariant.

\subsection{Self-consistent equation}
\label{subsec:selfconsistent}
 
We consider a generic barrier $B(S)$. Let us consider a trajectory starting at $(S_0,\delta_0)$ with $\delta_0 < B(S_0)$, and let $T$ be its first crossing of $B$. In this section we always write the conditioning explicitly: $f(S|S_0,\delta_0)$ is the probability density of $T$ and, as above, the mass fraction in haloes of mass $\geq M(S)$ reads
\begin{align}
    F(S|S_0,\delta_0)=\Prob_{S_0,\delta_0}\big[T\leq S\big]=\int_{S_0}^S \hspace{-3mm}\rd S'\,f(S'|S_0,\delta_0).
\end{align}

Let $\Pi(\delta,S|S_0,\delta_0)$ be the density, in $\delta<B(S)$, of the trajectories started at $(S_0,\delta_0)$ that have not crossed the barrier at $S$. In contrast with the free propagator $\Gk$, it is not normalized: $\int_{-\infty}^{B(S)}\Pi\,\rd\delta=1-F(S|S_0,\delta_0)$ is the survival probability, and $\Pi\leq\Gk$. It obeys the diffusion equation~\eqref{eq:diffusion} with the absorbing condition $\Pi(B(S),S|S_0,\delta_0)=0$ and the initial condition $\Pi(\delta,S_0|S_0,\delta_0)=\deltaD(\delta-\delta_0)$, and
\begin{align}
    f(S|S_0,\delta_0)=-\frac{\p}{\p S}\int_{-\infty}^{B(S)} \hspace{-5mm} \rd \delta \,\Pi(\delta,S|S_0,\delta_0).
\end{align}
This boundary-value problem has no closed-form solution for a generic barrier. We do not know how to compute the probability that the whole trajectory stays below the barrier, so we will instead compute the probability of being above the barrier at a given point.
 
First, by continuity of the trajectories, any trajectory that is above $B(S)$ at $S$ must have crossed the barrier before $S$. Therefore, the event $\{\delta(S)>B(S)\}$ is included in the event $\{T \leq S\}$.
 
Now, we decompose this event with respect to the ``time'' $S'$ of first crossing. At first crossing, the trajectory is at $B(S')$ by continuity. Since $T$ is a stopping time, the strong Markov property applies: the trajectory restarts from $B(S')$ as a new Brownian motion, so that $\delta(S) -\delta(S') \sim \mathcal{N}\big(B(S'), S-S'\big)$ for $S>S'$. Let
\begin{align}
    K(S,S')&\equiv\Prob_{S_0,\delta_0}\big[\delta(S)>B(S)\,\big|\,T=S'\big] \\
&=1-\Phi \bigg(\frac{B(S)-B(S')}{\sqrt{\tau'}}\bigg),\notag
    \quad ;\quad \tau'=S-S',
\end{align}
be the probability of being above the barrier at $S$ given that the first crossing happened at $S'$, where $\Phi$ is the cumulative distribution function of the standard normal distribution:
\begin{align}
    \Phi(x)= \frac{1}{2} \bigg[1 + \erf\bigg(\frac{x}{\sqrt{2}}\bigg)\bigg] = \frac{1}{2} \erfc \bigg(-\frac{x}{\sqrt{2}}\bigg).
\end{align}
We denote by $\varphi(x)=\Phi'(x)=e^{-x^2/2}/\sqrt{2\pi}$ the corresponding probability density. The free propagator of equation~\eqref{eq:transition} is then $\Gk(\delta,S|\delta',S')=\varphi\big((\delta-\delta')/\sqrt{S-S'}\big)/\sqrt{S-S'}$.
The kernel $K$ does not depend on $(S_0,\delta_0)$, since the past is forgotten at $S'$. It follows that, for $\delta_0<B(S_0)$,
\begin{align}
\label{eq:Volterra1st}
    1 - \Phi \bigg(\frac{B(S)-\delta_0}{\sqrt{S-S_0}}\bigg) = \int_{S_0}^S \hspace{-3mm}\rd S'\, f(S'|S_0,\delta_0)\, K(S,S'),
\end{align}
where the left-hand side is $\Prob_{S_0,\delta_0}[\delta(S)>B(S)]$, i.e., the probability of being above the barrier at $S$ for the  Brownian motion started at $(S_0,\delta_0)$. Note that, for a differentiable barrier, $K(S,S)\equiv\lim_{S'\to S^-}K(S,S')=\Phi(0)=1/2$, since $\big(B(S')-B(S)\big)/\sqrt{\tau'}\simeq-\Bd(S)\sqrt{\tau'}\to0$. Here and below, dots denote derivatives with respect to the variance, which plays the role of ``time'': $\Bd=\rd B/\rd S$ and $\Bdd=\rd^2 B/\rd S^2$.
 
\subsection{Buonocore--Nobile--Ricciardi equation}
\label{subsec:BNR}
 
Equation~\eqref{eq:Volterra1st} is a Volterra equation of the first kind for $f$, which is ill-conditioned numerically. Therefore, we shall regularize it.
 
First, the argument above holds for any level $\ell\geq B(S)$ instead of $B(S)$ alone, since $\{\delta(S)>\ell\}\subset\{\delta(S)>B(S)\}\subset\{T\leq S\}$. This gives the Fortet identity \citep[see][]{Fortet1943}
\begin{align}
    \label{eq:Fortet}
    1 - \Phi \bigg(\frac{\ell-\delta_0}{\sqrt{\tau_0}}\bigg) = \int_{S_0}^S \hspace{-3mm}\rd S'\, f(S'|S_0,\delta_0)  \bigg[1-\Phi \bigg(\frac{\ell-B(S')}{\sqrt{\tau'}}\bigg)\bigg],
\end{align}
where $\tau_0=S-S_0$ is the variance elapsed since the start and, as above, $\tau'=S-S'$ is the variance elapsed since the crossing.
Since $\rd\Phi\big((\ell-\delta')/\sqrt{S-S'}\big)/\rd\ell=\Gk(\ell,S|\delta',S')$, differentiating equation~\eqref{eq:Fortet} with respect to $\ell$ gives $-\Gk(\ell,S|\delta_0,S_0)$ on the left-hand side and $-\int f(S'|S_0,\delta_0)\,\Gk(\ell,S|B(S'),S')\,\rd S'$ on the right-hand side. Taking the limit $\ell\to B(S)^+$, we obtain
\begin{align}
    \label{eq:Fortet_diff}
    \GIB(S)&=\int_{S_0}^{S} \hspace{-3mm} \rd S'\,f(S'|S_0,\delta_0)\,\GBB(S,S'),
\end{align}
where the two propagators evaluated on the barrier are
\begin{subequations}
 \label{eq:GIB_GBB}
\begin{align}
 \label{eq:GIB}
 \GIB(S)&\equiv\Gk\big(B(S),S\,\big|\,\delta_0,S_0\big), \\
 \label{eq:GBB}
 \GBB(S,S')&\equiv\Gk\big(B(S),S\,\big|\,B(S'),S'\big).
\end{align}
\end{subequations}
$\GIB(S)$ is the free density at the barrier point $B(S)$ for a start at the initial point $(S_0,\delta_0)$ (it depends on $(S_0,\delta_0)$ parametrically, and the subscript $\mathrm{I}$ stands for ``initial''). $\GBB(S,S')$ is the free density at $B(S)$ for a start at the barrier point $B(S')$ at the earlier time $S'$ (the subscript $\mathrm{B}$ stands for ``barrier''). In words, equation~\eqref{eq:Fortet_diff} says that $\GIB(S)$ equals the sum, over first-crossing times $S'$, of $f(S'|S_0,\delta_0)$ times $\GBB(S,S')$. Note that these are free propagators: the paths are not absorbed at the barrier, so they include paths that cross the barrier and come back.
 
Second, we differentiate equation~\eqref{eq:Volterra1st} with respect to $S$. To that end, we use the Leibniz integral rule for differentiation \citep[see, e.g.,][]{protter1985}, which states that if $I(x)=\int_{a(x)}^{b(x)} g(x,t)\,\rd t$, then
\begin{align}
    \frac{\rd I}{\rd x} \!=\! g(x,b(x))\,\frac{\rd b}{\rd x} \!-\! g(x,a(x))\,\frac{\rd a}{\rd x} \!+\! \int_{a(x)}^{b(x)} \hspace{-4mm} \rd t\,\frac{\partial g(x,t)}{\partial x}.
\end{align}
Here $x=S$, $a=S_0$, $b=S$ and $g(S,S')=f(S'|S_0,\delta_0)\,K(S,S')$. Since $K(S,S)=1/2$, the upper limit contributes $f(S|S_0,\delta_0)/2$, whereas the lower limit, which does not depend on $S$, does not contribute.
We introduce the reduced variables
\begin{align}
    u_0=\frac{B(S)-\delta_0}{\sqrt{\tau_0}}, \qquad u'=\frac{B(S)-B(S')}{\sqrt{\tau'}},
\end{align}
so that the left-hand side of equation~\eqref{eq:Volterra1st} is $1-\Phi(u_0)$, $K(S,S')=1-\Phi(u')$, and, by equation~\eqref{eq:transition}, $\GIB(S)=\varphi(u_0)/\sqrt{\tau_0}$ and $\GBB(S,S')=\varphi(u')/\sqrt{\tau'}$. Using $\p u_0/\p S=\big[\Bd(S)-u_0/(2\sqrt{\tau_0})\big]/\sqrt{\tau_0}$ and $\p u'/\p S=\big[\Bd(S)-u'/(2\sqrt{\tau'})\big]/\sqrt{\tau'}$, we obtain the two derivatives:
\begin{subequations}
\begin{align}
    \frac{\rd}{\rd S}\big[1-\Phi(u_0)\big]&=-\Big[\Bd(S)-\frac{B(S)-\delta_0}{2\tau_0}\Big]\GIB(S),\\
    \frac{\p K}{\p S}(S,S')&=-\Big[\Bd(S)-\frac{B(S)-B(S')}{2\tau'}\Big]\GBB(S,S').
\end{align}
\end{subequations}
Collecting terms and multiplying by $2$, we obtain
\begin{align}
f(S|S_0,\delta_0)&=\Big[-2\Bd(S)+\frac{B(S)-\delta_0}{\tau_0}\Big]\GIB(S)\\
&\hspace{-4mm}+\hspace{-1mm}\int_{S_0}^{S} \hspace{-3mm}\rd S'f(S'|S_0,\delta_0)\Big[2\Bd(S)\!-\!\frac{B(S)\!-\!B(S')}{\tau'}\Big]\GBB(S,S').\notag
\end{align}
This is a Volterra equation of the second kind \citep{Zhang2006,Zentner2007}, but its kernel is singular on the diagonal: as $\tau'\to0$, the bracket tends to $\Bd(S)$, so the kernel behaves as $\Bd(S)/\sqrt{2\pi\tau'}$. This singularity is integrable but spoils the accuracy of numerical schemes. To remove it, we add to the right-hand side the quantity $\Bd(S)\,\big[\GIB(S)-\int_{S_0}^{S} f(S'|S_0,\delta_0)\GBB(S,S')\,\rd S'\big]$, which vanishes by equation~\eqref{eq:Fortet_diff}. It follows that
\begin{align}
    \label{eq:volterra_2nd_fS}
\boxed{f(S|S_0,\delta_0)=-2\Psi_0(S)+2\int_{S_0}^{S} \hspace{-3mm} \rd S' f(S'|S_0,\delta_0)\,\Psi(S,S')},
\end{align}
where
\begin{subequations}
\begin{align}
\Psi(S,S')&=\Big[\frac{\Bd(S)}{2}-\frac{B(S)-B(S')}{2\tau'}\Big]\GBB(S,S'),\\
\Psi_0(S)&=\Big[\frac{\Bd(S)}{2}-\frac{B(S)-\delta_0}{2\tau_0}\Big]\GIB(S),
\end{align}
\end{subequations}
with $\tau'=S-S'$ and $\tau_0=S-S_0$. Note that $\Psi_0$ depends on $(S_0,\delta_0)$ through $\tau_0$, $\delta_0$ and $\GIB$, whereas $\Psi$ does not.
This is the Buonocore--Nobile--Ricciardi (BNR) equation \citep{Buonocore_Nobile_Ricciardi_1987} for the first crossing of a Brownian motion over a generic barrier. The source term $\Psi_0$ carries the initial condition, through $\GIB$, while the kernel $\Psi$ carries the memory of earlier crossings, through $\GBB$. The bracket in $\Psi$ is the difference between the slope of the barrier at $S$ and its secant slope between $S'$ and $S$. A Taylor expansion yields $B(S)-B(S')=\Bd(S)\tau'-\tfrac12\Bdd(S)\tau'^2+\mathcal{O}(\tau'^3)$, so that the bracket is $\Bdd(S)\tau'/4+\mathcal{O}(\tau'^2)$, while $\GBB(S,S')=1/\sqrt{2\pi\tau'}\,\big[1+\mathcal{O}(\tau')\big]$. Hence
\begin{align}
    \label{eq:lim_diag_Psi}
\Psi(S,S')\simeq\frac{\Bdd(S)}{4\sqrt{2\pi}}\,\sqrt{\tau'}\;\xrightarrow[\tau'\to0]{}\;0.
\end{align}
The kernel is therefore continuous on the diagonal, where it vanishes. This makes the numerical resolution stable. In addition, $\Psi\equiv0$ if and only if the barrier is affine ($\Bdd\equiv0$), in which case $f=-2\Psi_0$ is given in closed form. We refer to Appendices~\ref{app:barrier_constant_sol} and \ref{app:barrier_linear_sol} for the details of these calculations. We also illustrate the numerical resolution of equation~\eqref{eq:volterra_2nd_fS} for the square-root barrier (Appendix~\ref{app:barrier_sqrt_sol}) in Appendix~\ref{app:num_sol_BNR}.

The conditional mass fraction and the CMF are then obtained as usual:
\begin{subequations}
\begin{align}
F(S|S_0,\delta_0)&=\int_{S_0}^{S}\hspace{-3mm}\rd S' f(S'|S_0,\delta_0),\\
 \frac{\rd n}{\rd M}(M|M_0,\delta_0)&=\frac{\overline{\rho}}{M}\,f(S|S_0,\delta_0)\,\Big|\frac{\rd S}{\rd M}\Big|,
\end{align}
\end{subequations}
where $S=\sigma^2(M,z)$.

In Appendix~\ref{app:conditional_BNR_convention}, we relate the first-crossing distribution $f(S|S_0,\delta_0)$ calculated in this section to the corresponding distribution obtained when using the present-day density convention. In addition, we show that any quantity that involves the first-crossing distribution through the product $f(S|S_0,\delta_0)\, \rd S$ does not depend on the convention we use. 
We also discuss how we can use this framework to study halo formation and merger rates in Appendix~\ref{app:halo_formation}.

\section{The Sheth--Tormen approximation}
\label{sec:ST02}

\subsection{The CMF}

In the case of the Press--Schechter formalism with a constant barrier $B(S)=\delta_{\rm c}$, it is possible to obtain the exact CMF  in a region characterized by a radius $R_0$ and a linear overdensity $\delta_0$ by applying the following transformation to the HMF \citep{Bond1991,Rubi_o_Mart_n_2008}\footnote{In practice, this transformation is applied to the first-crossing distribution $f(S)$ to obtain the conditional first-crossing distribution $f(S|S_0,\delta_0)$.}:
\begin{subequations}
  \begin{align}
    \delta_{\rm c} & \rightarrow \delta_{\rm c}-\delta_0 ,\\
    \sigma(R,z)^2 &\rightarrow \sigma(R,z)^2 - \sigma(R_0,z)^2.
  \end{align}
\end{subequations}
In fact, this transformation may be extended to the slightly more generic form \citep{Sheth2002,Rubi_o_Mart_n_2008} 
\begin{subequations}
  \begin{align}
    B(S) & \rightarrow  B(S)-\delta_0  ,\\
    \sigma(R,z)^2 &\rightarrow \sigma(R,z)^2 - \sigma(R_0,z)^2,
  \end{align}
\end{subequations}
which is also applicable in the case of a linear barrier (see Appendix~\ref{app:barrier_linear_sol}), provided we interpret the $\delta_{\rm c}$ in the exponential term as $B(S)$ and the one in the prefactor as $B(S_0)$. 

However, this transformation only works for barriers for which $\Bdd=0$, and as such, it cannot be directly applied to more general moving barriers, such as the Sheth--Tormen or extended Sheth--Tormen barriers. Therefore, their CMF must be calculated through an explicit resolution of the BNR equation~\eqref{eq:volterra_2nd_fS} or the diffusion equation~\eqref{eq:diffusion_equation_B}.

For a generic moving barrier, neither equation has a closed-form solution, and both must therefore be solved
numerically (see Appendix~\ref{app:num_sol_BNR} for a numerical resolution of the BNR equation). To avoid this cumbersome numerical calculation, \citet{Sheth2002} proposed a closed-form approximation of the first-crossing
distribution. 
 
\subsection{The approximation}
\label{subsec:st_approximation}

We use the ellipsoidal-collapse barrier
\begin{equation}
  B(S)=\sqrt{a}\,\delta_{\rm c}\left[1+\beta\left(\frac{S}{a\,\delta_{\rm c}^{2}}\right)^{\alpha}\right],
  \label{eq:ellipsoidal-barrier}
\end{equation}
with $a=0.707$, $ \beta=0.485$ and $\alpha=0.615$.

\subsubsection{Unconditional case}
\label{subsubsec:unconditional_st}

\begin{figure}
\centering
\includegraphics[width=0.49 \textwidth]{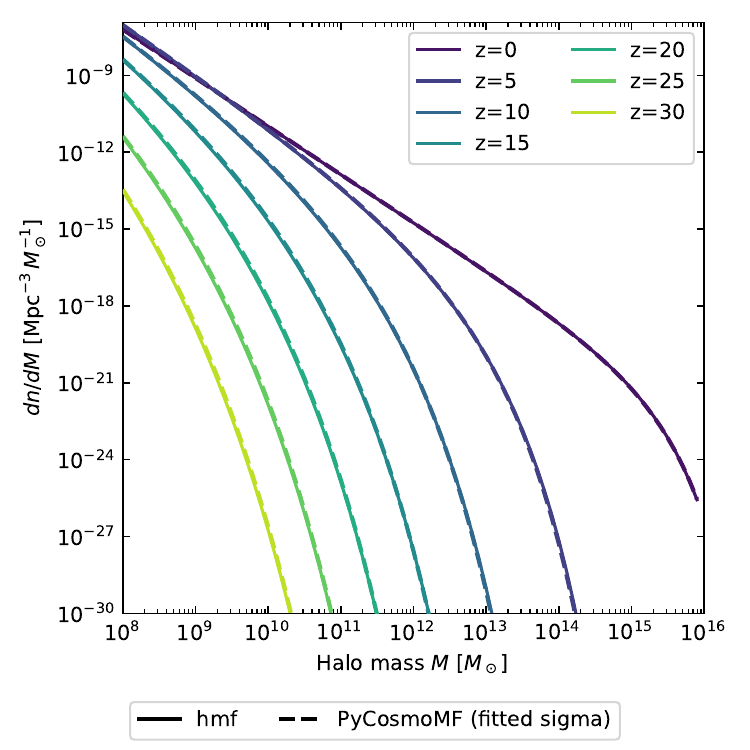}
\caption{Calculation of the unconditional mass function, $\rd n/\rd M$ (equation~\ref{eq:unconditional_mass_function}), for the Sheth--Tormen case (equation~\ref{eq:f_uncond_ST}). We represent the HMF as a function of halo mass $M$ for a selection of redshifts from $z=0$ to $z=30$. Our library \pycosmomf\ (dashed lines, see  Section~\ref{s:pycosmomf}) matches the results given by the \texttt{hmf} library (solid lines).
}
\label{fig:hmf_st}
\end{figure}

\citet{Sheth2001} give an approximation for the unconditional first-crossing distribution of the ellipsoidal-collapse barrier:
\begin{align}
    \label{eq:f_uncond_ST}
    f(S)=A \sqrt{\frac{a}{2\pi}}\bigg[1+\bigg(\frac{S}{a \delta_{\rm c}^2}\bigg)^p\bigg] \frac{\delta_{\rm c}}{S^{3/2}} \exp \bigg[-\frac{a \delta_{\rm c}^2}{2 S}\bigg],
\end{align}
where $p=0.3$, and
\begin{align}
    A=\bigg[1 + \frac{2^{-p}}{\sqrt{\pi}}\Gamma\bigg(\frac{1}{2}-p\bigg)\bigg]^{-1}
    =0.3222.
\end{align}
The (unconditional) collapsed mass fraction then reads \citep{Rubi_o_Mart_n_2008}
\begin{align}
    \label{eq:F_uncond_ST}
    F(S)=A \bigg[\erfc\bigg(\sqrt{\frac{a \delta_{\rm c}^2}{2 S}}\bigg) + \frac{2^{-p}}{\sqrt{\pi}}\Gamma\bigg(\frac{1}{2}-p, \frac{a \delta_{\rm c}^2}{2S}\bigg)\bigg],
\end{align}
where $\Gamma(s,x)$ is the upper incomplete gamma function, defined as
\begin{align}
    \Gamma(s,x)=\int_x^{\infty\hspace{-3mm}}\rd t\,e^{-t}t^{s-1}.
\end{align}
This formalism is known to provide a satisfactory fit to numerical simulations \citep{Jenkins2001}. We show in Figure~\ref{fig:hmf_st} that our implementation of the unconditional mass function -- using the library \pycosmomf\ (Section~\ref{s:pycosmomf}) and the fit formula we obtained for the density fluctuations $\sigma(R,z)$ (see Appendix~\ref{app:sigma_R}) -- is consistent with that of the \texttt{hmf} library \citep{Murray2013} over a range of redshifts $z$ and halo masses. We validate in  Appendices~\ref{app:barrier_constant_sol} and~\ref{app:fitted_mass_functions} our \pycosmomf\  implementation of other models against \texttt{hmf}.

\subsubsection{Conditional case}
\label{subsubsec:conditional_st}

\begin{figure}
\centering
\includegraphics[width=0.49 \textwidth]{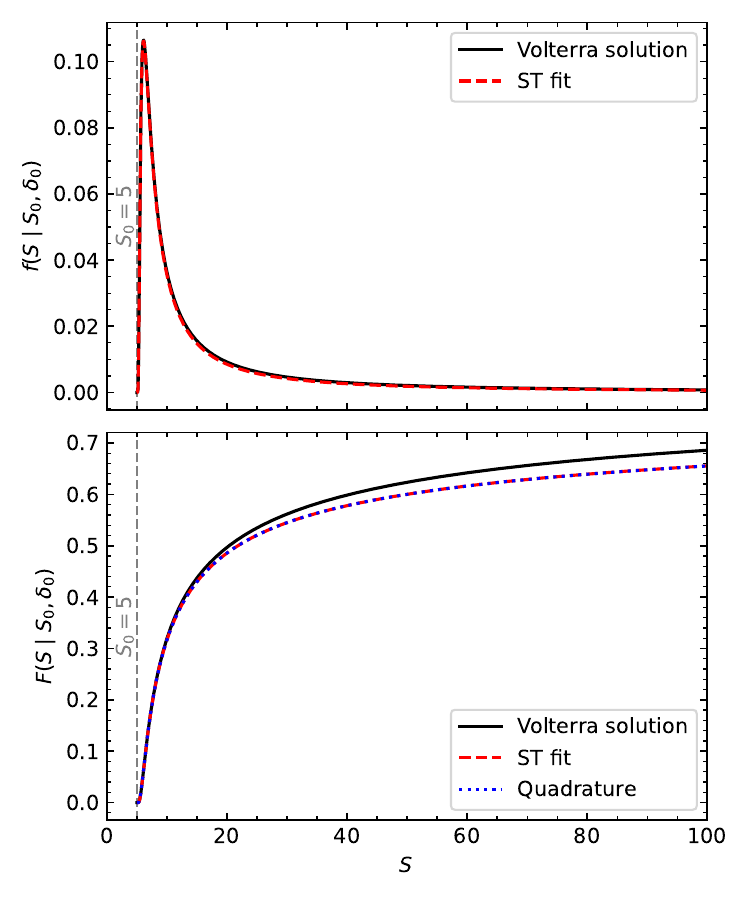}
\caption{ Calculation of the conditional first-crossing distribution $f_{\rm ST}(S\,|\,S_0,\delta_0)$ (top panel) and the conditional collapsed mass fraction $F(S\,|\,S_0,\delta_0)$ (bottom panel), where $S_0=5$ and $\delta_0=0.8$. We show in dashed red lines the ST fit given in equation~\eqref{eq:ST02-cond}, whereas the black solid lines correspond to the exact Volterra solution from the BNR equation~\eqref{eq:volterra_2nd_fS} for the ST barrier (equation~\ref{eq:ellipsoidal-barrier}). The dotted blue lines correspond to the fitted quadrature we obtained in equation~\eqref{eq:fit_final}, which provides an accurate approximation to the ST fit.
}
\label{fig:compare_ST_volterra}
\end{figure}

Since there is no exact analytical solution for the conditional first-crossing distribution of the ellipsoidal-collapse barrier, various approximations have been proposed. If we consider a walk starting at $S=S_0$, $\delta=\delta_0$, one of these approximations\footnote{Note that this fitting formula for the conditional first-crossing distribution only approximately reduces to the unconditional formula given in Section~\ref{subsubsec:unconditional_st} in the limit $S_0\to 0$ and $\delta_0\to 0$.} is \citep{Sheth2002,Del_Popolo_2002,Rubi_o_Mart_n_2008}
\begin{subequations}
      \label{eq:ST02-cond}
  \begin{align}
  f_{\rm ST}(S\,|\,S_0,\delta_0)&=\frac{|\Tay(S|S_0,\delta_0)|}{\sqrt{2\pi}\,\tau_0^{3/2}}
  \exp\!\bigg[-\frac{\bigl(B(S)-\delta_0\bigr)^{2}}{2\tau_0}\bigg],\\
  \Tay(S|S_0,\delta_0)&=\sum_{n=0}^{5}\frac{(S_0-S)^{n}}{n!}\,\frac{\partial^{n}}{\partial S^{n}}\bigl[B(S)-\delta_0\bigr].
  \end{align}
\end{subequations}
These approximations (equations~\ref{eq:f_uncond_ST}, \ref{eq:F_uncond_ST} and \ref{eq:ST02-cond}) satisfy the relations (e.g., equation~\ref{eq:fz_to_fo}) between the two conventions discussed in Appendix~\ref{app:conditional_BNR_convention}. Furthermore, they reproduce reasonably well the exact Volterra solution of the BNR equation~\eqref{eq:volterra_2nd_fS}, as we show in Figure~\ref{fig:compare_ST_volterra}, although the exact Volterra-based collapsed mass fraction amplitude is slightly underestimated by the ST fit.

\subsection{The motivation}

If $\Bdd=0$, only the first two terms of $\Tay$ survive and equation~\eqref{eq:ST02-cond} is exact. This occurs for the constant barrier (i.e., the PS model, see Appendix~\ref{app:barrier_constant_sol}) and the linear barrier (Appendix~\ref{app:barrier_linear_sol}). 
This structure (the barrier height at the end point $S$ in the exponent, the intercept at the
start in the prefactor) is what the approximation extends to curved barriers.

Now, we know that equation~\eqref{eq:volterra_2nd_fS} can be solved iteratively. The first term reads
\begin{subequations}
      \label{eq:first-iteration}
  \begin{align}
  f(S|S_0,\delta_0)&=-2\Psi_0(S)
  =\left[\frac{B(S)-\delta_0}{\tau_0}-\Bd(S)\right]\GIB(S) \notag\\
  &=\frac{\Tay_{\le1}}{\tau_0}\,\GIB(S),\\
  \Tay_{\le1}&=\bigl(B(S)-\delta_0\bigr)+(S_0-S)\,\Bd(S).
  \end{align}
\end{subequations}
This is equation~\eqref{eq:ST02-cond}
truncated at $n=1$: $\Tay_{\le1}$ is the tangent to the barrier at $S$ extrapolated back to
$S_0$. More generally, this iterative process generates a so-called Neumann series, which converges superlinearly \citep{logan2013}.

\subsection{Approximating the $F(S|S_0,\delta_0)$ integral}
\label{sec:approx_F}

In the case of the ST barrier, 
there is no analytic formula to compute $F(S|S_0,\delta_0)$ \citep{Parkinson_2007,Rubi_o_Mart_n_2008}: it must then be integrated numerically. However, this is a costly process, e.g., if we want to use it to model subgrid star formation \citep{meriot2023}. Indeed, we would then need to compute this integral for many different values of $S_0$ and $\delta_0$. 
Therefore, we shall derive in this section an approximate formula for $F(S|S_0,\delta_0)$.  
Throughout this
section, we set $\tau=S-S_0$, $\tau'=S'-S_0$ (note that these definitions differ from those of Section~\ref{sec:cmf}) and $\Tay_0=B(S_0)-\delta_0>0$
(if $\Tay_0\leq 0$, then $F=1$). The quantity to be approximated is
\begin{equation}
F(S|S_0,\delta_0)=\int_0^{\tau}\rd\tau'\,
\frac{|\Tay(S')|}{\sqrt{2\pi}\,\tau^{\prime 3/2}}
\exp\bigg[-\frac{(B(S')-\delta_0)^2}{2\tau'}\bigg],
\label{eq:fit_start}
\end{equation}
where $S'=S_0+\tau'$ and $\Tay(S')\equiv\Tay(S'|S_0,\delta_0)$. For the barrier
of equation~\eqref{eq:ellipsoidal-barrier},
\begin{align}
\Tay(S')&=\sqrt{a}\,\delta_{\rm c}-\delta_0 \\
&+\sqrt{a}\,\delta_{\rm c}\,\beta\bigg(\frac{S'}{a\delta_{\rm c}^2}\bigg)^{\alpha}
\sum_{n=0}^{5}\binom{\alpha}{n}\bigg(\frac{S_0}{S'}-1\bigg)^{n}.\notag
\end{align}
We first set $\mu=\Tay_0/\sqrt{\tau'}$, such that
$\rd\tau'/\tau^{\prime3/2}=-2\,\rd\mu/\Tay_0$, and define
$\mu_1=\Tay_0/\sqrt{\tau}$. Equation~\eqref{eq:fit_start} becomes
\begin{equation}
F(S|S_0,\delta_0)=\sqrt{\frac{2}{\pi}}\int_{\mu_1}^{\infty}\rd\mu\,e^{-\mu^2/2}\,h,
\label{eq:fit_mu}
\end{equation}
with
\begin{equation}
h=\frac{|\Tay(S')|}{\Tay_0}
\exp\bigg[-\frac{(B(S')-\delta_0)^2-\Tay_0^2}{2\tau'}\bigg],
\quad \tau'=\frac{\Tay_0^2}{\mu^2}.
\label{eq:fit_h}
\end{equation}
The singular factor $\tau^{\prime-3/2}$ has been absorbed, and $h=1$ for a
constant barrier. Writing $h=1+(h-1)$ isolates the corresponding solution,
\begin{equation}
F(S|S_0,\delta_0)=\erfc\bigg(\frac{\mu_1}{\sqrt{2}}\bigg)
+\sqrt{\frac{2}{\pi}}\int_{\mu_1}^{\infty}\rd\mu\,e^{-\mu^2/2}\,(h-1).
\end{equation}
Finally, we set $\mu^2=\mu_1^2+y^2$, such that $\rd\mu=y\,\rd y/\mu$, which
maps the integration range onto $[0,\infty)$ for all parameters:
\begin{equation}
F(S|S_0,\delta_0)=\erfc\bigg(\frac{\Tay_0}{\sqrt{2\tau}}\bigg)
+e^{-\Tay_0^2/2\tau}\int_0^{\infty}\rd y\,\rho(y)\,g(y),
\label{eq:fit_exact}
\end{equation}
where
\begin{equation}
\rho(y)=\sqrt{\frac{2}{\pi}}\,e^{-y^2/2},
\quad
g(y)=(h-1)\,\frac{y}{\mu},
\quad
\tau'=\frac{\tau\,\Tay_0^2}{\Tay_0^2+y^2\tau},
\end{equation}
and $y/\mu=y\sqrt{\tau'}/\Tay_0$. Equation~\eqref{eq:fit_exact} is exactly
equivalent to equation~\eqref{eq:fit_start}. The weight $\rho$ is normalized to
unity, $0\leq y/\mu\leq1$, and, since $B$ is increasing,
$0\leq h\leq|\Tay(S')|/\Tay_0$.

\paragraph{Quadrature.} 
The only approximation consists in replacing the integral of
equation~\eqref{eq:fit_exact} by a finite sum,
\begin{equation}
\int_0^{\infty}\rd y\,\rho(y)\,g(y)\simeq\sum_{i=1}^{N}w_i\,g(y_i).
\end{equation}
The collapsed fraction then reads
\begin{equation}
\boxed{F(S|S_0,\delta_0)\!\simeq\!\erfc\bigg(\frac{\Tay_0}{\sqrt{2\tau}}\bigg)
\!+\!e^{-\Tay_0^2/2\tau}\sum_{i=1}^{N}w_i\,y_i\,\frac{\sqrt{\tau_i}}{\Tay_0}\,(h_i-1)},
\label{eq:fit_final}
\end{equation}
with
\begin{subequations}
\begin{align}
\tau_i&=\frac{\tau\,\Tay_0^2}{\Tay_0^2+y_i^2\tau},\\
h_i&=\frac{|\Tay(S_0+\tau_i)|}{\Tay_0}
\exp\bigg[-\frac{(B(S_0+\tau_i)-\delta_0)^2-\Tay_0^2}{2\tau_i}\bigg].
\end{align}
\end{subequations}
The function $g$ varies over several scales in $y$, set by $\mu_1$ and by the
power law of the barrier. As a consequence, the Gauss quadrature associated with
the weight $\rho$ converges slowly. We therefore determine the nodes and weights
numerically.

\paragraph{Determination of the nodes and weights.} 
The fit uses a regular grid of $24\times30\times30$ points, equally spaced in
$\log_{10}(S_0/a\delta_{\rm c}^2)\in[-3,1]$,
$\log_{10}(\tau/a\delta_{\rm c}^2)\in[-3,2]$ and
$\delta_0/\sqrt{a}\,\delta_{\rm c}\in[-1,1.15]$, respectively, with the end points
included. We keep the 20\,659 points that satisfy
$\Tay_0/\sqrt{a}\,\delta_{\rm c}\geq0.02$ and $F\leq1$. The reference value of $F$
is obtained by adaptive quadrature of equation~\eqref{eq:fit_start} in the variable
$\ln\tau'$, with an absolute tolerance of $10^{-12}$. The lower limit is set to
$\tau'=\hat{\Tay}_0^2 a\delta_{\rm c}^2/80$, where
$\hat{\Tay}_0=\Tay_0/\sqrt{a}\,\delta_{\rm c}$, below which the integrand is
negligible.

The initial guess is the $N$-point Gauss quadrature of weight $\rho$. The $2N$
parameters $(\ln y_i,w_i)$ are then adjusted with the
\texttt{least\_squares} routine of \texttt{SciPy}, without capping the value of
equation~\eqref{eq:fit_final}. The result for $N=5$, $\alpha=0.615$ and $\beta=0.485$
is given in Table~\ref{tab:fit_nodes} (G: Gaussian quadrature; F: fitted quadrature). 
\begin{table}
\caption{Nodes and weights of equation~\eqref{eq:fit_final} for $N=5$, for the $N$-point Gauss quadrature (G) and the fitted quadrature (F).}
\label{tab:fit_nodes}
\centering
\begin{tabular}{|c|c|c||c|c|}
\hline
$i$ & $y_i$ [G] & $w_i$ [G] & $y_i$ [F] & $w_i$ [F] \\
\hline
1 & 0.14176 & 0.28030 & 0.01328 & 0.01811 \\
2 & 0.68280 & 0.44270 & 0.05546 & 0.05694 \\
3 & 1.50041 & 0.23856 & 0.18929 & 0.17467 \\
4 & 2.51692 & 0.03751 & 0.58636 & 0.42482 \\
5 & 3.77561 & 0.00093 & 1.57296 & 0.32243 \\
\hline
\end{tabular}
\end{table}
The sum of the weights, $0.997$, remains
close to the normalization of $\rho$, although this was not imposed. The absolute
errors are listed in Table~\ref{tab:fit_errors}. When computing the errors, both equation~\eqref{eq:fit_final} and
the reference are capped at unity.
\begin{table}
\caption{Absolute error on $F$ with respect to the numerical integral of
equation~\eqref{eq:fit_start}.}
\label{tab:fit_errors}
\centering
\begin{tabular}{|l|c|c|c|}
\hline
Method & Max. & 99th perc. & rms \\
\hline
Gauss, $N=5$ & $8.7\times10^{-2}$ & $2.2\times10^{-2}$ & $5.4\times10^{-3}$ \\
Fitted, $N=5$ & $2.9\times10^{-3}$ & $2.1\times10^{-4}$ & $6.2\times10^{-5}$ \\
\hline
\end{tabular}
\end{table}

\begin{table*}\centering
\caption{Per-evaluation speed-up of the fitted $f_{\rm coll}$ (5 nodes) relative to the
integrated expression, on the $61\,250$-point accuracy grid, on a personal laptop. $t_{\rm ref}$ and $t_{\rm fit}$ are
mean times per evaluation; the speed-up is $t_{\rm ref}/t_{\rm fit}$ for each point.
``Aggregate'' is $\sum t_{\rm ref}/\sum t_{\rm fit}$.
}
\label{tab:speedup}
\begin{tabular*}{\textwidth}{@{\extracolsep{\fill}}lrrcccccc}
\toprule
Implementation & $t_{\rm ref}$ [$\mu$s] & $t_{\rm fit}$ [$\mu$s] & Mean $\pm$ std & Geo.\ mean & Median & 5\% / 95\% & Frac.\ $<1$ & Aggregate \\
\midrule
Python + NumPy (SciPy \texttt{quad})             & 266  & 45   & $5.9 \pm 2.9$   & 5.0  & 5.5  & 1.9 / 9.8  & 1.4\% & 5.9  \\
Python, pure \texttt{math} (SciPy \texttt{quad}) & 45.7 & 3.8  & $12.1 \pm 7.8$  & 10.3 & 11.8 & 4.0 / 20.7 & 1.5\% & 12.0 \\
C++ \texttt{-O3} (GSL \texttt{qags})             & 3.5  & 0.30 & $11.8 \pm 5.6$  & 10.0 & 11.3 & 3.7 / 19.1 & 1.4\% & 11.7 \\
Julia \texttt{-O3} (QuadGK)                      & 5.3  & 0.47 & $11.3 \pm 12.9$ & 10.1 & 11.7 & 3.1 / 19.5 & 1.4\% & 11.2 \\
\bottomrule
\end{tabular*}
\end{table*}

The problem is invariant under the rescaling of $S$ by $a\delta_{\rm c}^2$ and of
$B$ and $\delta_0$ by $\sqrt{a}\,\delta_{\rm c}$. The nodes and weights thus do
not depend on $a$ or $\delta_{\rm c}$.
They do, however, depend on the shape parameters $\alpha$ and $\beta$ of the barrier. Applications using a different calibration of the ST barrier, such as the one adopted in \texttt{21cmFAST} \citep{Davies2025}, must therefore refit the nodes and weights, following the procedure described above.

\begin{figure}
\centering
\includegraphics[width=0.99 \columnwidth]{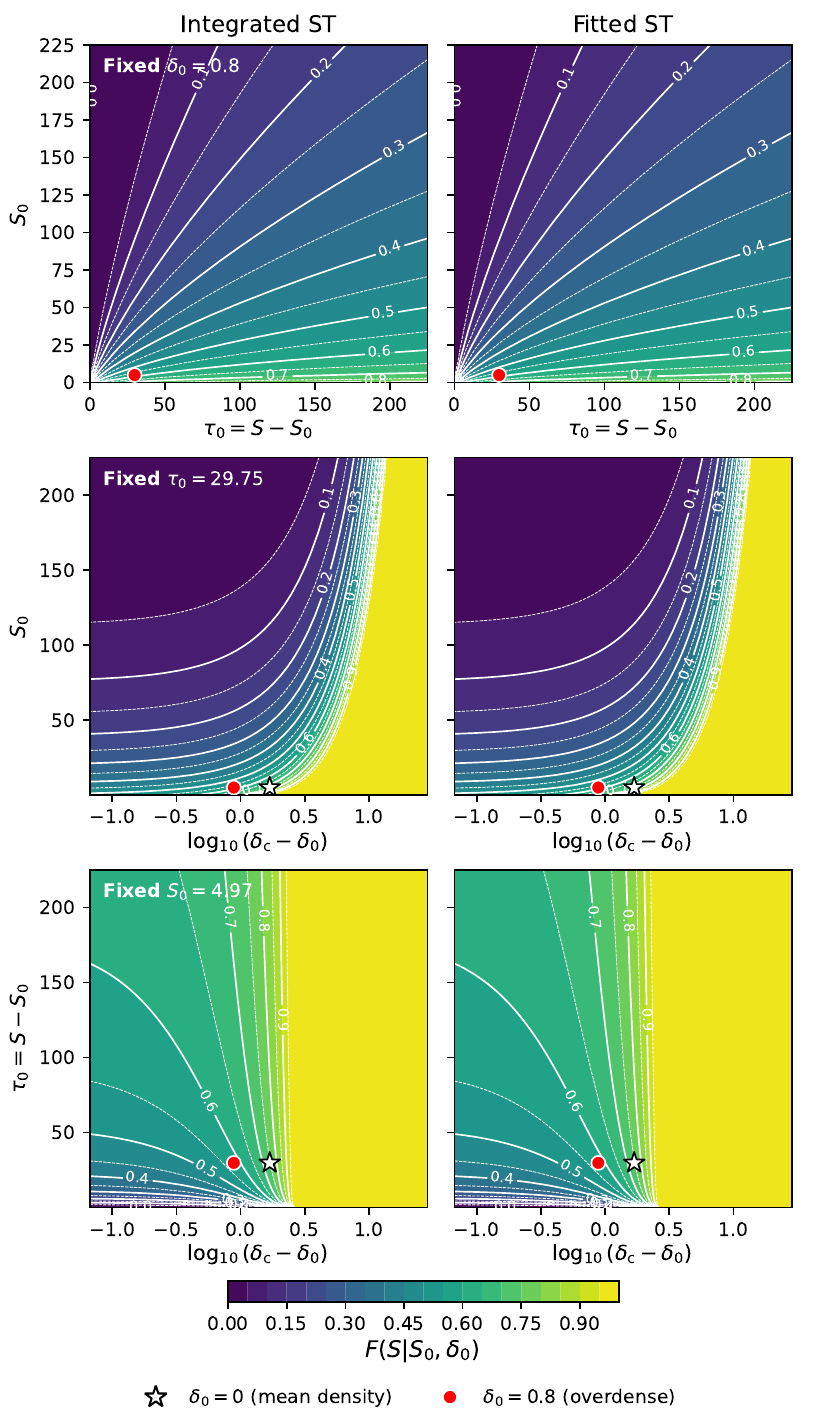}
\caption{
Conditional Sheth--Tormen collapsed fraction, $F(S|S_0,\delta_0)$, obtained by numerical integration (\textit{left panels}) and from the fitted quadrature of equation~\eqref{eq:fit_final} (\textit{right panels}).
\textit{Top panels:} Dependence on \((\tau_0,S_0)\), where \(\tau_0=S-S_0\), at fixed linear overdensity \(\delta_0=0.8\).
\textit{Middle panels:} Dependence on \((\log_{10}(\delta_{\rm c}-\delta_0),S_0)\) at fixed \(\tau_0=29.75\).
\textit{Bottom panels:} Dependence on \((\log_{10}(\delta_{\rm c}-\delta_0),\tau_0)\) at fixed \(S_0=4.97\).
Solid contours are spaced by \(0.1\) in $F(S|S_0,\delta_0)$, and dashed contours mark the intermediate values.
The reference values correspond to a descendant halo of mass \(M_0=10^{12}\,M_\odot\) and a minimum progenitor mass \(M_{\min}=10^8\,M_\odot\), with \(S_0=S(M_0)\) and \(\tau_0=S(M_{\min})-S(M_0)\) at redshift $z=0$.
White stars and red circles indicate mean-density (\(\delta_0=0\)) and overdense (\(\delta_0=0.8\)) environments, respectively. Overall, the fitted quadrature reproduces the numerical integration results accurately across the explored parameter space.
}
\label{fig:compare}
\end{figure}

\begin{figure}
\centering
\includegraphics[width=0.49 \textwidth]{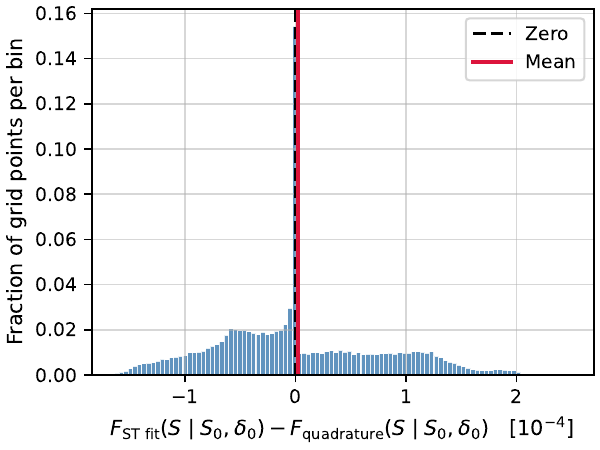}
\caption{Comparison of the fitted quadrature of the conditional collapsed mass fraction (equation~\ref{eq:fit_final}) against the exact integrated ST fit. We evaluated these quantities on the grid given in the \textit{Accuracy} paragraph of Section~\ref{sec:approx_F}, and show the histogram of their difference. We obtain a very close agreement between the fitted quadrature and the exact integrated ST fit.
}
\label{fig:fcoll_compare_integrated}
\end{figure}

\paragraph{Accuracy.} A visual inspection suggests that this fitted quadrature accurately reproduces the behaviour of the exact ST formula (Figures~\ref{fig:compare_ST_volterra} and~\ref{fig:compare}). We test equation~\eqref{eq:fit_final} on a grid of
$50^3$ points, with $a=0.707$ and $\delta_{\rm c}=1.68647$, in the region delimited by
\begin{itemize}
\item $\sigma_{\min} \in [0.01, 15]$, linearly spaced,
\item $\sigma_0 \in[0.01, 15]$, linearly spaced,
\item $\delta_{\rm NL} \in[-0.99,20]$, linearly spaced in $\ln(1+\delta_{\rm NL})$,
\end{itemize}
which covers any reasonable physical parameters encountered in cosmological applications. We keep the 61\,250 points with $\sigma_{\min}>\sigma_0$ and $\Tay_0>0$. Only 24\% of them lie inside the fitting range, so this also tests the extrapolation of the nodes and weights. The integral of equation~\eqref{eq:fit_start} exceeds unity at 130 of these points (up to 1.14), because the approximate distribution of \citet{Sheth2002} is not normalized. We therefore cap both this reference and equation~\eqref{eq:fit_final} at unity before computing the error. We obtain a mean error of $2.2\times10^{-6}$, a standard deviation of $8.3\times10^{-5}$, a 99th percentile of the absolute error of $2.1\times10^{-4}$, and a maximum absolute error of $3.0\times10^{-3}$ (Figure~\ref{fig:fcoll_compare_integrated}). Only 8 points have an absolute error above $10^{-3}$. They have $\sigma_0=0.01$, $\sigma_{\min}>8$ and $\delta_{\rm NL}$ between 12 and 15, which is far from any physical region of interest.

We present in Table~\ref{tab:speedup} the per-evaluation speed-up of the fitted $F(S|S_0,\delta_0)$ relative to the integrated expression. 
The fit is about $11$--$12$ times faster than the
integral in each of the pure Python, C++ and Julia \citep{JuliaCite} implementations, with a median of $\approx 11$--$12$
and a 5\%--95\% range of roughly $3$--$21$. This factor reflects the algorithmic difference:
the fit needs five fixed evaluations of the integrand, whereas the adaptive quadrature used for the reference value 
needs many to reach $10^{-12}$ accuracy. The NumPy implementation gains only $\approx 6\times$ per point because NumPy
pays a fixed cost per array operation, which is large compared with the arithmetic on
single-element arrays; this penalizes the model, which performs many such operations,
more than the reference, whose integrand is called with scalars. Absolute times differ
between languages because the Python interpreter executes each operation individually and
calls back into Python from \texttt{quad} at every integrand evaluation, whereas C++ and Julia
compile the full loop; the compiled fit takes $0.3$--$0.5\,\mu$s per point against
$3.8\,\mu$s in pure Python. The small difference between C++ and Julia may be due in part to
the different integrators (GSL \texttt{qags} versus QuadGK) and was not profiled.
The $\approx1.4\%$ of points with a speed-up below unity are those for which the reference
returns zero immediately because the integration range is empty, so there is
nothing to accelerate.

\subsection{Application}
\label{subsec:application}

The collapsed fraction $F(S|S_0,\delta_0)$ (equation~\ref{eq:fit_final}) may be used to estimate the fraction of mass that has collapsed into haloes of total mass greater than $M_{\min}$, in a given region of space, e.g., in cosmological simulations. To that end, we first measure the mass $M_0$ of the (spherical) region under consideration, from which we obtain the corresponding Lagrangian radius $Q_0$ such that $M_0=\frac{4\pi}{3} \overline{\rho} Q_0^3$. We can then compute the density fluctuation $\sigma_0=\sigma(Q_0,z)=\sigma(Q_0)\,D(z)$ at the redshift of interest $z$ using the fit provided by equation~\eqref{eq:fit_sigma}, and therefore the variance $S_0=\sigma_0^2$. We repeat this procedure to convert $M_{\min}$ into a Lagrangian radius $Q_{\min}$, then a variance $S_{\min}=\sigma^2(Q_{\min},z)$ at the same redshift. 
Second, we measure the true (comoving) matter density $\rho$ in the region at redshift $z$ and infer the non-linear overdensity $\delta_{\rm NL}=(\rho/\overline{\rho})-1$ in the region. The latter can then be converted into the corresponding linear overdensity $\delta_0$ using equation~\eqref{eq:deltaL_from_deltaNL}. 

Once we have computed $f_{\rm coll}(z) = F(S_{\min}|S_0,\delta_0)$ at redshift $z$, we can use it to estimate the effective fraction of stellar mass that is created and the corresponding photon emission. Following, e.g., \citet{meriot2023}, we let $f_{\star} \in [0,1]$ be the fraction of matter already converted into stars, and let $\rho_{\star}= \rho f_{\star}$, where $\rho$ is the total matter density over the region. Then the effective fraction of stellar mass created during some simulation timestep $\Delta t$ reads 
\begin{align}
{df}_{\star} = (f_{\rm coll} - f_{\star}) \frac{\Delta t}{\tau_{\rm SF}},
\end{align}
where $\tau_{\rm SF}$ is the characteristic timescale for star formation. It is a free parameter -- as is $M_{\min}$ -- which should be calibrated to reproduce the desired star formation history. In parallel, we update  $f_{\star}$ by adding $d f_{\star}$ to its previous value. 
We may then compute the number density of photons emitted in a cell during a given timestep $\delta t\leq \Delta t$ \citep[which may stand for the timestep of a thermochemistry subcycle, see e.g.][]{Rosdahl2013} as
\begin{align}
\Delta N = \rho \,{df}_{\star}   \dot{N}\,\delta t,
\end{align}
where $\dot{N}$ is the stellar emissivity constant, in photons emitted per unit total mass and per unit time, which should be calibrated to produce the appropriate hydrogen ionization history.

\begin{figure}
\centering
\includegraphics[width=0.49 \textwidth]{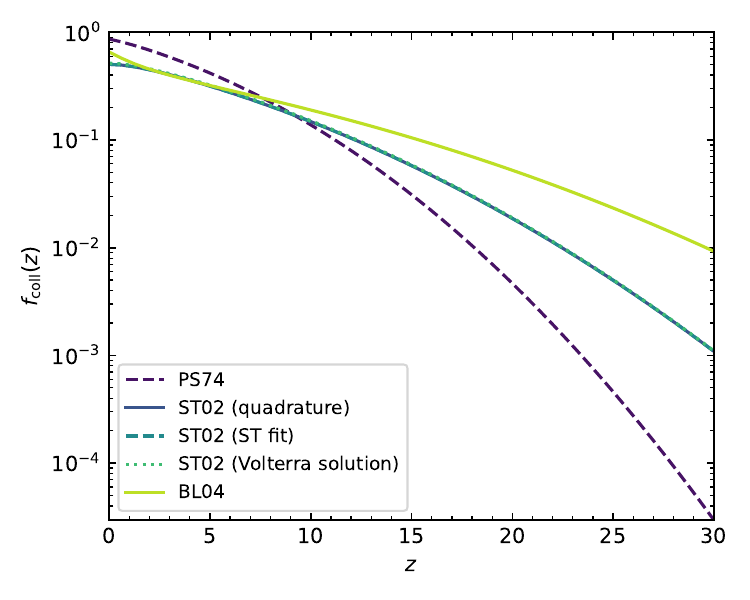}
\caption{Evolution of the collapsed fraction $f_{\rm coll}(z)$ as a function of redshift, for $M_{\min}=8\,M_{\odot}$, for a region of comoving size $R_0=1$ cMpc and linear overdensity $\delta_0=0.8$. Our fitted quadrature (quadrature, see equation~\ref{eq:fit_final}) closely matches the exact integrated ST fit (ST fit, see Section~\ref{subsubsec:conditional_st}), as well as the exact Volterra solution (Volterra solution, see equation~\ref{eq:volterra_2nd_fS}). The model used by \citet{Barkana_2004} (BL04, see Appendix~\ref{app:barkana_loeb}), as well as the Press--Schechter model (PS74, see equation~\ref{eq:F_PS}), are significantly different from the ST model at high redshift.}
\label{fig:fcoll_z}
\end{figure}

As an illustration, we represent the evolution of $f_{\rm coll}(z)$ in Figure~\ref{fig:fcoll_z} for $M_{\min}=10^8\,M_{\odot}$, for a region of comoving size $R_0=1$ cMpc and linear overdensity $\delta_0=0.8$. We show that our fitted quadrature is a close match to the exact integrated ST fit as well as the exact Volterra solution, whereas the models of \citet{Barkana_2004} and Press--Schechter deviate significantly at high redshift.

\section{The \pycosmomf\ package}
\label{s:pycosmomf}

This section describes the design and implementation of \pycosmomf, a comprehensive Python package for computing cosmological mass functions and quantities derived from excursion-set theory. The package provides a unified, well-tested framework for the analytical and numerical methods discussed in Sections~\ref{sec:cmf}--\ref{sec:ST02} and Appendices~\ref{app:sigma_R}--\ref{app:fitted_mass_functions}.

\subsection{Package structure}
\label{subs:pycosmomf_design}

\pycosmomf\ is organized into seven main modules reflecting the mathematical structure of excursion-set theory:
\begin{enumerate}
\item \textbf{barriers:} Implementations of excursion-set barriers, including Press--Schechter, Linear, Sheth--Tormen, and Square-Root variants (Appendix~\ref{app:exact_barrier_models}). Each barrier model supports both the redshift-$z$ convention and the present-day density convention described in Appendix~\ref{app:conditional_BNR_convention}.

\item \textbf{crossing\_laws:} First-crossing distributions and collapsed mass fractions, encompassing Press--Schechter, Linear, Sheth--Tormen, Square-Root, and Barkana--Loeb prescriptions (Section~\ref{subsec:st_approximation}, Appendices~\ref{app:exact_barrier_models} and \ref{app:barkana_loeb}). This module includes both conditional and unconditional forms, with analytical solvers for each model and a numerical Volterra integral-equation solver for arbitrary barriers (Appendix~\ref{app:num_sol_BNR}). 

\item \textbf{halo\_mass\_functions:} Conditional and unconditional halo mass functions derived from the first-crossing distributions (Section~\ref{subsec:physical_interpretation}), including Warren, Jenkins, and Peacock unconditional fitting models (Appendix~\ref{app:fitted_mass_functions}), as well as progenitor halo mass functions for understanding hierarchical structure assembly (Appendix~\ref{app:halo_mass_function_progenitors}). The unconditional mass functions (HMF)
 have been tested against the \texttt{hmf} package \citep{Murray2013}, and are consistent with its predictions (see Figures~\ref{fig:hmf_st}, \ref{fig:hmf_ps} and \ref{fig:hmf_fitted}).

\item \textbf{density:} Cosmological density variance calculations. The user may use the fitting formula given by \citet{Eisenstein1998} using the no-wiggle power spectrum or the fitted expression we obtained in this paper (equation~\ref{eq:fit_sigma}). An optional \texttt{CAMB} interface enables direct computation of linear matter power spectra with arbitrary cosmologies.

\item \textbf{halo\_formation\_times:} Probability distributions of halo-formation redshifts and scale factors, computed via integration of the collapsed mass fraction over cosmic time, connecting excursion-set predictions to observable formation epochs (Appendix~\ref{app:halo_formation_time}).

\item \textbf{halo\_accretion\_rates:} Mass accretion rate per unit $\ln(a)$ for a halo of given mass at a given redshift (Appendix~\ref{app:halo_accretion_rate}), for the PS constant barrier, the ST moving barrier and the square-root barrier models. It also provides a method for computing the accretion rate from the exact Volterra solution of a given barrier.

\item \textbf{utils:} Utility functions for mass-radius conversions and the Volterra solver infrastructure supporting arbitrary barrier shapes without closed-form solutions.
\end{enumerate}
The package design emphasizes modularity and extensibility. Each barrier and crossing-law model is implemented as a self-contained class inheriting from a common interface, permitting straightforward addition of new models. All computations respect the two-convention framework established in Section~\ref{subsec:objectives} and Appendix~\ref{app:conditional_BNR_convention} (redshift-$z$ and present-day density conventions), enabling users to work consistently in either convention or to compare results across conventions as a validation.

\subsection{Numerical solvers}
\label{subs:pycosmomf_solvers}

For barrier shapes without closed-form first-crossing distributions, \pycosmomf\ provides a numerical Volterra integral-equation solver based on the BNR equation~\eqref{eq:volterra_2nd_fS}. This solver enables computation of the first-crossing density $f(S|S_0, \delta_0)$ and collapsed mass fraction $F(S|S_0, \delta_0)$ for arbitrary monotonic barriers by discretizing the domain in $S$. The solver supports both single and double-barrier geometries (relevant for excursion-set predictions of mergers and secondary halo populations, see Appendix~\ref{app:halo_formation}), with adjustable precision and step-size controls.

\subsection{Redshift and cosmology support}
\label{subs:pycosmomf_cosmology}

\pycosmomf\ is built to support arbitrary redshifts and cosmologies. The default density fluctuation provider uses the \citet{Eisenstein1998} power spectrum normalized to the latest cosmological parameters measured by \citet{Planck2020} (Table~\ref{tab:parameters_planck}), providing $\sigma(R, z)$ and its derivative $\rd \sigma / \rd R$ with high accuracy. However, the user may choose to use a custom cosmology instead. The package includes precomputed \citet{Planck2020} and \citet{Yoshida_2003} cosmology settings, and allows user-defined cosmologies through the \texttt{Cosmology} class.

For applications requiring bespoke power spectra, the optional \texttt{CAMBPowerSpectrum} provider integrates with the \texttt{CAMB} code \citep{Lewis2000}, enabling direct computation of the linear matter power spectrum and variance for any cosmological model. This flexibility permits detailed studies of how predictions vary with cosmological parameters.

\section{Conclusions and perspectives}
\label{s:conclusions_perspectives}

In this work, we aimed to provide a self-contained derivation of the main results of the so-called excursion set theory. In particular, we addressed the computation of the collapsed mass fraction in a given region of space, which is a key ingredient of subgrid star-formation models, in the context of that theory. Our main results are the following.

\paragraph{Excursion set theory review.} We reviewed the excursion set theory for uncorrelated random walks (Section~\ref{sec:cmf}), from the statistics of the smoothed density field to the diffusion equation obeyed by the trajectories. From the self-consistent equation for the survival density, we derived the first-crossing distribution in the regular Buonocore--Nobile--Ricciardi (BNR) Volterra form (equation~\ref{eq:volterra_2nd_fS}), valid for a generic barrier. We also related the redshift-$z$ and present-day density conventions (Appendix~\ref{app:excursion_set_conventions}), and recovered the exact solutions for the constant, linear and square-root barriers (Appendix~\ref{app:exact_barrier_models}).

\paragraph{Collapsed mass fraction approximation.}  The collapsed mass fraction associated with the \citet{Sheth2002} conditional first-crossing distribution has no analytical form, and therefore its calculation requires an explicit numerical integration, unlike its \citet{PS1974} counterpart. Yet, the ST model better reproduces the results of numerical simulations. In this paper, we showed that the ST collapsed mass fraction could be accurately approximated by a fitted quadrature that contains only  functions that are commonly implemented in numerical libraries, with a maximum absolute error of $3.0\times10^{-3}$. Furthermore, we showed that this fitted formula is about $11$--$12$ times faster than the adaptive numerical integration in pure Python, C++ and Julia implementations.

\paragraph{Density fluctuation fit.}  Independently, we provided a fit of the density fluctuation $\sigma(R)$ for the \citet{Planck2020} cosmology (equation~\ref{eq:fit_sigma}), with a maximum absolute error of $0.02$ for $1\,\mathrm{ckpc}\leq R\leq10\,\mathrm{cGpc}$. Combined with the previous result, it can anyone to convert the total mass within a spherical region (hence, its effective Lagrangian radius) into the density fluctuation and variance of that region. 

\paragraph{Python package.}  We released \pycosmomf\ (Section~\ref{s:pycosmomf}), a public Python package that implements the barriers, the first-crossing distributions and the unconditional and conditional halo mass functions (including fitted models, Appendix~\ref{app:fitted_mass_functions}). It also includes a Volterra solver for arbitrary barriers (Appendix~\ref{app:num_sol_BNR}), support for arbitrary cosmologies and power spectra, and halo formation statistics: progenitor mass functions, formation times and accretion rates (Appendix~\ref{app:halo_formation_app}). For the accretion rate, we found that the Taylor-based ST approximation has divergent terms in the limit of vanishing time steps. However, we showed numerically that retaining only its finite part yielded an accretion rate that was qualitatively consistent with the one computed from the true Volterra-based solution. 

\paragraph{Future work.} The ST collapsed fraction and the density fluctuation fit presented in this paper have immediate applications. The fit of the density fluctuation $\sigma(R)$ is useful on its own, as it allows anyone to quickly and accurately compute the variance of the density field at any scale and any redshift on the fly without using the computationally expensive \texttt{CAMB} library, against which it is fitted. The package \pycosmomf\ provides a tested and convenient implementation of the halo mass functions -- both conditional and unconditional -- and may be used as a convenient tool in the post-treatment of cosmological studies. The analytical approximation of the ST collapsed mass fraction that we derived in this paper is simple, accurate and computationally efficient, and can be effortlessly incorporated into existing simulation frameworks, including the \texttt{Dyablo} code \citep{Delorme2025}.  As we mentioned in Section~\ref{subsec:application}, the conditional collapsed mass fraction may be used as a subgrid module to model star formation and photon emission in cosmological simulations of large volume with low resolution. In particular, this setup should be particularly relevant for simulations that aim to capture the large-scale 21\,cm signal from the epoch of reionization, as \citet{meriot2023}  did   with the PS formalism in the  \texttt{Licorice} code.

\section*{Data Distribution}

The  data underlying this article 
are available upon reasonable request to the corresponding author. 
The source code, tests, and documentation are maintained on GitHub (\href{https://github.com/KerwannTEP/PyCosmoMF}{https://github.com/KerwannTEP/PyCosmoMF}) under an open-source license, ensuring reproducibility and enabling community contributions. The package is published on PyPI and installable via standard Python package managers.

\section*{Acknowledgements}

This work is partially supported  by the grant ExaSKAle ANR-24-CE31-5182 of the French Agence Nationale de la Recherche. 
This project was provided with computing HPC and storage resources by GENCI at IDRIS thanks to the grant 2025-AD010417292 on the supercomputer Jean Zay's H100 partition.

\appendix

\counterwithin{figure}{section}
\renewcommand\thefigure{\thesection\arabic{figure}}

\counterwithin{table}{section}
\renewcommand\thetable{\thesection\arabic{table}}

\section{Density fluctuations}
\label{app:sigma_R}

\begin{figure}
\centering
\includegraphics[width=0.49 \textwidth]{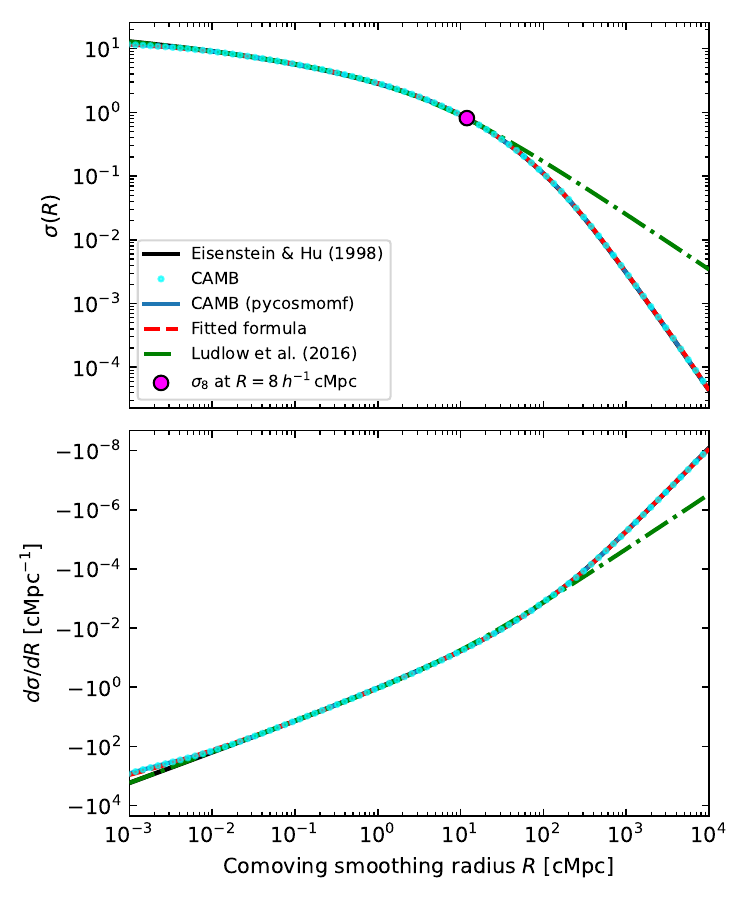}
\caption{\textit{Top panel:} Comparison of our fitted $\sigma(R)$ (in dashed red lines, see equation~\ref{eq:fit_sigma}) against the calculation made using the \texttt{CAMB} Python package (in solid blue lines for our implementation in \pycosmomf; in light blue points for the raw \texttt{CAMB} output). Our fit closely matches the \texttt{CAMB} results across the entire range of $R$ values considered. For comparison, we also show the older fit given by  \citet{Eisenstein1998} (in solid black lines), as well as the fit given by \citet{Ludlow_2016} (in dash-dotted green lines). We display in magenta the $\sigma_8$ given in Table~\ref{tab:parameters_planck}. \textit{Bottom panel:} Same comparisons for the derivative $\rd \sigma(R)/\rd R$. 
}
\label{fig:compare_sigma}
\end{figure}

We use the cosmological parameters measured by \citet{Planck2020}, which we gather in Table~\ref{tab:parameters_planck}.
\begin{table}
\centering
\setlength{\tabcolsep}{.5em}
\begin{tabular}{|c|c|c|c|}
\hline
Parameter& Symbol& Value & Unit
\\
\hline
Hubble constant& $H_0$  &67.32 & $\mathrm{km}/\mathrm{s}  /\mathrm{Mpc}  $
\\
Scalar spectral index& $n_{\rm s}$& 0.96605  & --
\\
Clustering amplitude& $\sigma_8$ & 0.8120&  --
\\
Baryon density& $\Omega_{\rm b}  h^2$ & 0.022383  &  --
  \\
Cold DM density& $\Omega_{\rm c}  h^2$ & 0.1201  &  --
\\
Matter density& $\Omega_{\rm m} h^2$ & 0.14314  &  --
 \\
Curvature density& $\Omega_{\rm K} h^2$ & 0 &  --
 \\
\hline
\end{tabular}
\caption{Cosmological parameters \textit{Planck2018} TT,TE,EE+lowE+lensing, measured by  \citet{Planck2020}, and given in table~1 therein.}
\label{tab:parameters_planck}
\end{table}
In particular, we obtain $h=0.6732$ and $\Omega_{\rm DE} \,h^2=0.3101$. We also use the value $T_{\rm CMB}=2.7255\, \mathrm{K}$ \citep{Fixsen2009}. 
Now, we define the growth factor $D(z)$ \citep{Carroll1992}:
\begin{subequations}
\begin{align}
\Omega_{\mathrm{ m},z} &= \frac{\Omega_{\rm m} (1+z)^3}{\Omega_{\rm m} (1+z)^3+\Omega_{\rm DE}} ,\\
\Omega_{\mathrm{ DE},z} &= \frac{\Omega_{\rm DE} }{\Omega_{\rm m} (1+z)^3+\Omega_{\rm DE}} ,\\
g(z) &= \frac{5}{2 (1+z
)} \frac{\Omega_{\mathrm{ m},z}}{\Omega_{\mathrm{ m},z}^{4/7} \!-\! \Omega_{\mathrm{ DE},z} \!+\! \big(1\!+\!\frac{1}{2}\Omega_{\mathrm{ m},z}  \big) \big(1\!+\!\frac{1}{70}\Omega_{\mathrm{ DE},z} \big)} ,\\
D(z)&= \frac{g(z)}{g(0)}.
\end{align}
\end{subequations}
Then the linear mass power spectrum is given by \citet{Komatsu2009} as 
\begin{align}
P(k,z)= P(k,z=0) D(z)^2,
\end{align}
where $P(k,z=0)$ is calculated using the \texttt{CAMB} Python package. The power spectrum is normalized such that the amplitude of density fluctuation $\sigma(R,z)$, defined by 
\begin{align}
\sigma^2(R,z)=\frac{1}{(2\pi)^3} \int_0^{\infty} \hspace{-3mm} \rd k \,4 \pi k^2 \, P(k,z) W(k R)^2,
\end{align}
matches the measure $\sigma^2(R=8 \,h^{-1} \mathrm{cMpc}, z=0)=\sigma_8^2$, where
\begin{align}
W(x) = \frac{3 (\sin x - x \cos x)}{x^3}.
\end{align}
We have $\sigma(R,z) = \sigma(R) D(z)$, where
\begin{align}
\sigma^2(R)=\frac{1}{(2\pi)^3} \int_0^{\infty} \hspace{-3mm}\rd k \,4 \pi k^2 \, P(k,z=0) W(k R)^2.
\end{align}
Both functions are dimensionless. Using standard theorems on parameter-dependent integrals, we can show that $\sigma(R)$ is finite for any $R \geq 0$ (i.e., including 0), and continuous for all $R \geq 0$, as long as $n_s<1$. However, the convergence of the integral for $R=0$ is prohibitively slow.  
Using \texttt{PySR} \citep{Cranmer2023}, we obtain the fit, for ${1 \mathrm{ckpc} \leq R\! \leq \!10 \, \mathrm{cGpc}}$: 
\begin{align}
\label{eq:fit_sigma}
\boxed{
\begin{aligned}
\sigma(R) &\!=\! \exp\big[1.86523 - 2.52053\,R^{0.16864}
\!+\! 1.260265\,B(R)^{-E(R)}\big], \\
B(R) &\!=\! 0.02551197 + 0.03489333\,R^{\,0.073516\ln R + 0.29098}, \\
E(R) &\!=\! 0.027522203\,\exp\!\left(1.3643\,R^{0.110057}\right),
\end{aligned}
}
\end{align}
with a maximum absolute error of $0.02$. Here, $R$ should be given in $\mathrm{cMpc}$\footnote{In particular, there is no $h$ value in the units.}. Figure~\ref{fig:compare_sigma} shows that our fitted $\sigma(R)$ closely matches the results obtained from the \texttt{CAMB} Python package across the entire range of $R$ values considered, and improves on the fits given by \citet{Eisenstein1998} and \citet{Ludlow_2016}.

\section{Exact barrier models}
\label{app:exact_barrier_models}

\subsection{The constant barrier}
\label{app:barrier_constant_sol}

\begin{figure}
\centering
\includegraphics[width=0.49 \textwidth]{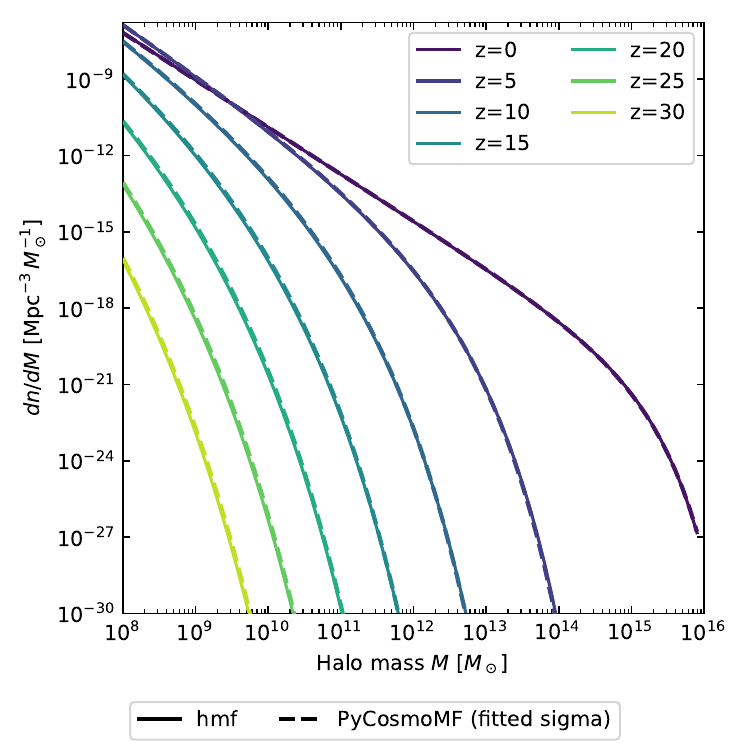}
\caption{Same as in Figure~\ref{fig:hmf_st}, in the case of the constant Press--Schechter barrier (Appendix~\ref{app:barrier_constant_sol}).  Our library \pycosmomf\ (dashed lines, see  Section~\ref{s:pycosmomf}) matches the results given by the \texttt{hmf} library (solid lines).
}
\label{fig:hmf_ps}
\end{figure}

Let us consider the constant barrier $B(S)=\delta_{\rm c}$. It follows that $\Bd(S)=0$ and $B(S)=B(S')$, hence $\Psi(S,S')=0$ and
\begin{align}
    \Psi_0(S) = -\frac{\delta_{\rm c}-\delta_0}{2\tau_0}\,\GIB(S).
\end{align}
Therefore, equation~\eqref{eq:volterra_2nd_fS} yields
\begin{align}
    f(S|S_0,\delta_0)=\frac{\delta_{\rm c}-\delta_0}{\sqrt{2\pi}\,(S-S_0)^{3/2}}\,\exp\!\Big[-\frac{(\delta_{\rm c}-\delta_0)^2}{2(S-S_0)}\Big].
\end{align}
This is the classical conditional first-crossing distribution \citep{PS1974,Bond1991,Lacey1993}, and it follows that
\begin{align}
    \label{eq:F_PS}
F(S|S_0,\delta_0)=\erfc\bigg[\frac{\delta_{\rm c}-\delta_0}{\sqrt{2(S-S_0)}}\bigg].
\end{align}
We show in Figure~\ref{fig:hmf_ps} that \pycosmomf\ correctly reproduces the unconditional halo mass function given by the \texttt{hmf} library for the constant Press--Schechter barrier.

\subsection{The linear barrier}
\label{app:barrier_linear_sol}

Let us consider the linear barrier $B(S)=B(0)+\gamma\,S$. Therefore, $\Bd(S)=\gamma$ and $B(S)-B(S')=\gamma\tau'$, so that $\Psi(S,S')=0$ and
\begin{align}
\Psi_0=\Big[\frac\gamma2\!-\!\frac{B(0)\!+\!\gamma S\!-\!\delta_0}{2\tau_0}\Big]\GIB(S)\!=\!-\frac{B(S_0)\!-\!\delta_0}{2\tau_0}\GIB(S).\!
\end{align}
Therefore, equation~\eqref{eq:volterra_2nd_fS} yields
\begin{align}
f(S|S_0,\delta_0)=\frac{B(S_0)-\delta_0}{\sqrt{2\pi}\,(S-S_0)^{3/2}}\exp\!\Big[-\frac{(B(S)-\delta_0)^2}{2(S-S_0)}\Big].
\end{align}
This is the inverse-Gaussian law. The collapsed mass fraction then reads 
\begin{align}
    \label{eq:fcoll_linear_exact}
    F(S|S_0,\delta_0)&=\frac{1}{2}\bigg[e^{-2 \,\gamma \Tay(S_0)}\erfc\bigg(\frac{\Tay(S_0)-\gamma \,(S-S_0)}{\sqrt{2(S-S_0)}}\bigg) \\
    &\hspace{5mm} + \erfc\bigg(\frac{\Tay(S_0)+\gamma (S-S_0)}{\sqrt{2(S-S_0)}}\bigg)\bigg],\notag
\end{align}
where we let $\Tay(S_0)=B(S_0)-\delta_0$.

\subsection{The square root barrier}
\label{app:barrier_sqrt_sol}

\subsubsection{Conditional case}

We consider the moving barrier $B(S)=B(0)+\beta \sqrt{S}$, with $B(0)=\sqrt{a} \delta_{\rm c}$,  $S_0>0$ and $\delta_0 \neq 0$ such that $\delta_0<B(S_0)$. Let $\Pi(\delta,S|S_0,\delta_0)$ be the density of trajectories that have not yet crossed the barrier. For $S>S_0$, we showed that it satisfies the diffusion equation
\begin{subequations}
\label{eq:diffusion_equation_B}
\begin{align}
    \frac{\p \Pi}{\p S}&=\frac{1}{2}\frac{\p^2 \Pi}{\p \delta^2}
     ,\\
    \Pi(B(S),S|S_0,\delta_0)&=0,\\
    \Pi(\delta,S_0|S_0,\delta_0)&=\deltaD(\delta-\delta_0),
\end{align}
\end{subequations}
with domain $\delta<B(S)$. 

We let $x=(B(0)-\delta)/\sqrt{S}$, $\eta=\ln S$ and $\Pi=p(x,\eta)/\sqrt{S}$. The wall $B(S)=\delta$ becomes the fixed line $x=-\beta$. The diffusion equation can then be rewritten in the form
\begin{align}
    \frac{\p p}{\p \eta}=\frac{1}{2}\frac{\p^2 p}{\p x^2} + \frac{1}{2} \frac{\p (x p)}{\p x}.
\end{align}
This is a Fokker--Planck equation for an Ornstein--Uhlenbeck (OU) process, with drift $-x/2$  and unit diffusion in $\eta$. Its domain is $x>-\beta$, and its initial condition is a Dirac delta function at 
\begin{align}
x_0=w=\frac{B(0)-\delta_0}{\sqrt{S_0}}.
\end{align}
We look for solutions by separating variables: $p(x,\eta)=\chi(x) \exp[-\lambda(\eta-\eta_0)/2]$. Then
\begin{align}
    \chi''+x \chi' +(1+\lambda)\chi=0.
\end{align}
If we let $\chi(x)=h(x)\exp[-x^2/4]$, then
\begin{align}
    h''+\bigg(\lambda+\frac{1}{2}-\frac{x^2}{4}\bigg)h=0,
\end{align}
which is Weber's equation. It follows that $h(x)=D_{\lambda}(x)$ are the parabolic cylinder functions, with the conditions that $D_{\lambda}(-\beta)=0$ and that these functions fall to zero at infinity. This gives an infinite set of increasing eigenvalues $\lambda$ and eigenfunctions $D_{\lambda}(x)$.

Now, the $D_{\lambda}$ functions are orthogonal functions, with square norm
\begin{align}
    I_{\lambda}=\int_{-\beta}^{\infty}\hspace{-3mm} \rd x\,D_{\lambda}^2(x)=-D_{\lambda}'(-\beta) \p_{\lambda} D_{\lambda}(-\beta).
\end{align}
Applying the initial conditions, it follows that 
\begin{align}
    p(x,\eta)=e^{(w^2-x^2)/4}\sum_{\lambda} \bigg(\frac{S_0}{S}\bigg)^{\lambda/2} \frac{D_{\lambda}(w)D_{\lambda}(x)}{I_{\lambda}}.
\end{align}
Since the first crossing distribution equals the exiting flux at $x=-\beta$, we obtain:
\begin{align}
    \label{eq:fS_cond_sqrt}
    f(S|S_0,\delta_0)=\frac{e^{(w^2-\beta^2)/4}}{2S}\sum_{\lambda}\bigg(\frac{S_0}{S}\bigg)^{\lambda/2}  \frac{D_{\lambda}(w)D'_{\lambda}(-\beta)}{ I_{\lambda}},
\end{align}
We then obtain a series expression for the collapsed mass fraction:
\begin{align}
F(S|S_0,\delta_0)=e^{(w^2-\beta^2)/4}\sum_{\lambda}\frac{D_{\lambda}(w)D'_{\lambda}(-\beta)}{\lambda I_{\lambda}}\bigg[1- \bigg(\frac{S_0}{S}\bigg)^{\lambda/2}  \bigg].
\end{align}
Now, since the survival probability of the Ornstein--Uhlenbeck walker is 1 at the start, we can obtain the identity
\begin{align}
\sum_{n=0}^{\infty} c_n = 1 
\quad;\quad 
c_n=e^{(w^2-\beta^2)/4}\frac{D_{\lambda_n}(w)D'_{\lambda_n}(-\beta)}{\lambda_n I_{\lambda_n}},
\end{align}
by integrating $p(x,\eta)$ over $x$ from $-\beta$ to $\infty$ at $\eta=\ln S_0$. 
However, if we truncate that summation, then the above formulation is biased. This is made worse by the slow, oscillating convergence of the summation. It is therefore better to use the form:
\begin{align}
    \label{eq:F_cond_sqrt}
F(S|S_0,\delta_0)=1 - e^{(w^2-\beta^2)/4}\sum_{\lambda} \bigg(\frac{S_0}{S}\bigg)^{\lambda/2} \frac{D_{\lambda}(w)D'_{\lambda}(-\beta)}{\lambda I_{\lambda}} .
\end{align}

\subsubsection{Unconditional case}

The conditional expression is ill-defined at $S_0=0$ and $\delta_0=0$. Nonetheless, we can adapt the derivation of the previous section, with the initial condition for $S_0=0$ and $\delta_0=0$. 

Using the eigenfunction expansion over parabolic cylinder functions and the initial condition at \(\delta=0\), we obtain
\begin{equation}
    f(S)
    =
    \frac{e^{-\beta^2/4}}{2S}
    \sum_{\lambda}
    \frac{
        D_\lambda'(-\beta)
    }{
        I_\lambda}
    \left(\frac{a\,\delta_{\rm c}^2}{S}\right)^{\lambda/2}.
\end{equation}
The collapsed fraction then yields
\begin{equation}
    F(S)
    =
    1-e^{-\beta^2/4}
    \sum_{\lambda}
    \frac{ D_\lambda'(-\beta)}{\lambda I_{\lambda}}
    \left(\frac{a\,\delta_{\rm c}^2}{S}\right)^{\lambda/2}.
\end{equation}

\section{Solving the BNR equation}
\label{app:num_sol_BNR}

We discretize the ``time'' variable: $S_0<S_1<\dots<S_N$ with $\tau_i=S_i-S_0$, $B_i=B(S_i)$, $\dot B_i=\Bd(S_i)$, and we look for $f_i= f(S_i|S_0,\delta_0)$ with $f_0=0$. 

Since $\Psi_{ii}=0$, the trapezoidal rule with weights $w_j=\tfrac12(S_{j+1}-S_{j-1})$ yields:
\begin{align}
f_i=-2\Psi_{i0}+2\sum_{j=1}^{i-1}w_j\,f_j\,\Psi_{ij},
\end{align}
with $\Psi_{i0}=\Psi_0(S_i)$ and $\Psi_{ij}=\Psi(S_i,S_j)$. 
Each $f_i$ depends only on the $f_j$ with $j<i$: this is a forward substitution, hence there is no need to solve a linear equation. Its complexity is $\mathcal{O}(N^2)$.

\begin{figure}
\centering
\includegraphics[width=0.49 \textwidth]{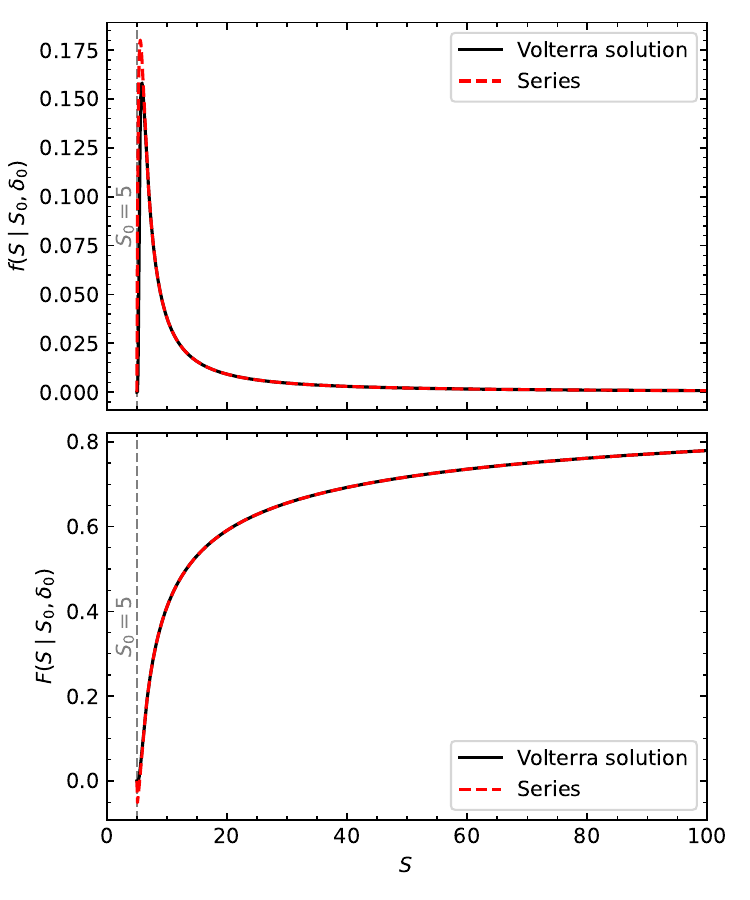}
\caption{Same as in Figure~\ref{fig:compare_ST_volterra}, in the case of the square-root barrier (Appendix~\ref{app:barrier_sqrt_sol}). The exact Volterra solution from the BNR equation~\eqref{eq:volterra_2nd_fS} perfectly matches the analytical expressions of $f(S|S_0,\delta_0)$ and $F(S|S_0,\delta_0)$ almost everywhere. We observe a mismatch for both functions near $S=S_0$: this is the result of the series truncation in equations~\eqref{eq:fS_cond_sqrt} and \eqref{eq:F_cond_sqrt}, whose convergence is slow near $S_0$.
}
\label{fig:compare_square_volterra}
\end{figure}

We illustrate the numerical solution of the BNR equation for the square-root barrier (Appendix~\ref{app:barrier_sqrt_sol}) in Figure~\ref{fig:compare_square_volterra}. We observe a perfect match between the Volterra solution and the analytical expressions almost everywhere, except near $S=S_0$ where the truncation of the series in equations~\eqref{eq:fS_cond_sqrt} and \eqref{eq:F_cond_sqrt} affects their convergence.

\section{Halo formation via excursion set theory}
\label{app:halo_formation_app}

As in Section~\ref{sec:cmf}, we consider a sphere of (comoving) radius $R_0$ around some (Lagrangian) position $\bx$, with linear overdensity $\delta_0$ and mass $M_0$. In this Appendix, we keep the superscripts $(z)$ and $(0)$ explicit in order to distinguish the two conventions, with the notation of Section~\ref{subsec:objectives}: $S^{(z)}=S(M,z)$, $S_0^{(z)}=S(M_0,z)$, $\delta^{(z)}=\delta(M,z)$ and $\delta_0^{(z)}=\delta(M_0,z)$, and similarly at $z=0$. A prime denotes a dummy variable (e.g., $S^{\prime(z)}$ is a first-crossing variance) and a dot denotes a derivative with respect to the variance, as in Section~\ref{subsec:BNR}.

\subsection{Conventions for excursion set}
\label{app:excursion_set_conventions}

In the main text, we used the convention in which we consider trajectories at a given (reference) redshift $z$, and we dropped the superscript $(z)$. We then used the density fluctuation $\sigmaz=\sigma(M,z)$ associated with a mass $M$ and the variance $\Sz=\sigma^2(M,z)$, as well as $\sigmaz_0=\sigma(M_0,z)$ and $\Sz_0=\sigma^2(M_0,z)$.

In the context of excursion set theory, a region with linear overdensity $\deltaz(\Sz)$ at redshift $z$ will collapse if the linear overdensity crosses the barrier $B(\Sz)$: $\deltaz(\Sz) \geq B(\Sz)$. Note that the functional form of $B$ does not depend explicitly on the redshift $z$. In the case of the PS barrier, the linear overdensity $\deltaz(\Sz)$ would then have to cross the barrier $B(\Sz)=\delta_{\rm c}$, meaning that the linear overdensity threshold would be $\delta_{\rm c}$.

Alternatively, we may instead extrapolate the random walk at $z$ into a random walk at $z=0$. This is the second convention (the ``present-day'' density convention) we mentioned in Section~\ref{subsec:objectives}. Indeed, the linear overdensity can be extrapolated to $z=0$ through the relations $\deltaz(\Sz)=\delta(\Sz,z)=\delta(M,z)=\delta(M,z=0)\, D(z)=\delta(\So,z=0)\, D(z) = \deltao(\So)\, D(z)$, where we defined $\deltao(\So) = \delta(\So,z=0)=\delta(M,z=0)$. 
It follows that the variance is $\Sz=S(M,z)=S(M,z=0)\,D(z)^2=\So\, D(z)^2$. Therefore,
\begin{align}
&\deltaz(\Sz) \geq B(\Sz) \Leftrightarrow \deltao(\So)\, D(z) \geq B(\So D(z)^2) \notag\\
\Leftrightarrow \, &\deltao(\So)  \geq \frac{B(\So D(z)^2) }{D(z)} \eqdef \Bz(\So).
\end{align}
In the case of the PS barrier, the linear overdensity $\deltao(\So)$ must cross the barrier $\Bz(\So)=\delta_{\rm c}/D(z)$, hence the linear overdensity threshold is $\delta_{\rm c}/D(z)$.

\begin{figure*}
\centering
\includegraphics[width=0.95 \textwidth]{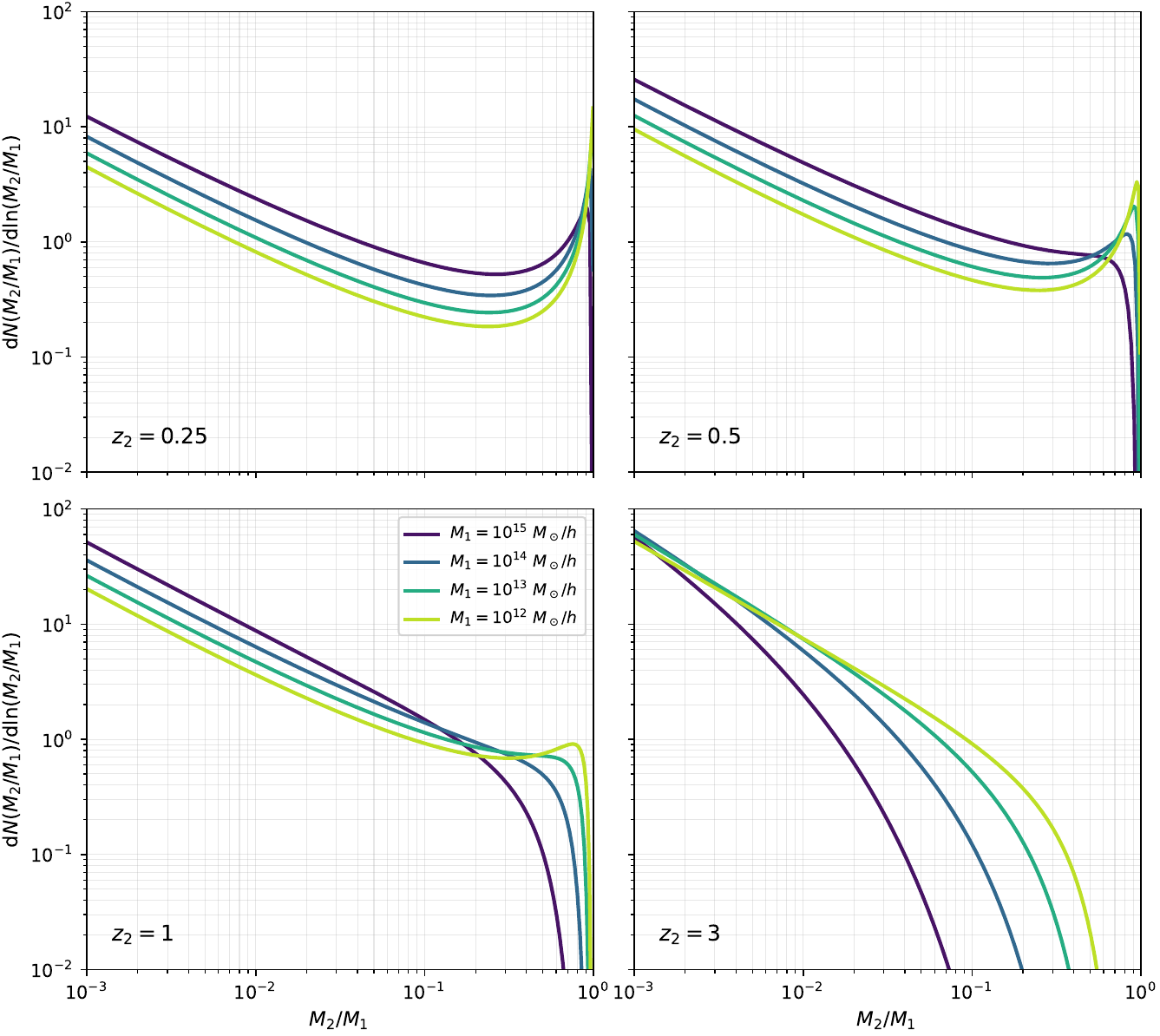}
\caption{Reproduction of figure~6 of \citet{Zentner2007} using \pycosmomf.
}
\label{fig:compare_halo_cmf}
\end{figure*}

\subsection{The conditional BNR equation}
\label{app:conditional_BNR_convention}

Recall that, in the $z$ convention, the free propagator of equation~\eqref{eq:transition} reads
\begin{align}
    \Gk^{(z)}(\deltaz,\Sz|\deltazp,\Szp) \!=\! \frac{1}{\sqrt{2\pi(\Sz\!-\!\Szp)}} \exp \bigg[-\frac{(\deltaz\!-\!\deltazp)^2}{2(\Sz\!-\!\Szp)}\bigg],
\end{align}
and that the conditional first-crossing distribution $\fz(\Sz|\Sz_0,\deltaz_0)$ is the solution of the BNR equation~\eqref{eq:volterra_2nd_fS}:
\begin{align}
\fz(\Sz|\Sz_0,\deltaz_0)&=-2\Psi^{(z)}_0(\Sz) \\
&+2\int_{\Sz_0}^{\Sz}\hspace{-3mm} \rd \Szp\fz(\Szp|\Sz_0,\deltaz_0)\,\Psi^{(z)}(\Sz,\Szp),\notag
\end{align}
where
\begin{subequations}
\begin{align}
\Psi^{(z)}(\Sz,\Szp)&=\Big[\frac{\Bd(\Sz)}{2}-\frac{B(\Sz)-B(\Szp)}{2(\Sz-\Szp)}\Big]\GBB^{(z)}(\Sz,\Szp), \\
 \Psi^{(z)}_0(\Sz)&=\Big[\frac{\Bd(\Sz)}{2}-\frac{B(\Sz)-\deltaz_0}{2(\Sz-\Sz_0)}\Big]\GIB^{(z)}(\Sz),
\end{align}
\end{subequations}
with we have that $\GIB^{(z)}(\Sz)=\Gk^{(z)}\big(B(\Sz),\Sz\,\big|\,\deltaz_0,\Sz_0\big)$ and $\GBB^{(z)}(\Sz,\Szp)=\Gk^{(z)}\big(B(\Sz),\Sz\,\big|\,B(\Szp),\Szp\big)$ (equations~\ref{eq:GIB_GBB}). Here $\Bd(\Sz)=\rd B/\rd\Sz$.

Let us compute these quantities in the extrapolated convention $z=0$. Since $\deltaz=D(z)\,\deltao$ and $\Sz=D(z)^2\,\So$, the free propagator becomes
\begin{align}
    \Gk^{(z)}(\deltaz,\Sz|\deltazp,\Szp) = \frac{\Gk^{(0)}(\deltao,\So|\deltaop{},\Sop)}{D(z)},
\end{align}
where $\Gk^{(0)}$ is the free propagator of equation~\eqref{eq:transition} written for the variables $(\deltao,\So)$. 
Recall that $B(\Sz)=D(z)\,\Bz(\So)$, with $\So=\Sz/D(z)^2$. Therefore, $\Bd(\Sz)=\dot{B}_z(\So)/D(z)$, and
\begin{subequations}
\begin{align}
\Psi^{(z)}(\Sz,\Szp)&=\frac{\Psi^{(0)}(\So,\Sop)}{D(z)^2}, \\
 \Psi^{(z)}_0(\Sz)&=\frac{ \Psi^{(0)}_0(\So)}{D(z)^2},
\end{align}
\end{subequations}
where $\Psi^{(0)}$ and $\Psi^{(0)}_0$ are defined as $\Psi^{(z)}$ and $\Psi^{(z)}_0$, with $B$ replaced by $\Bz$, and $(\Sz,\Szp,\deltaz_0,\Sz_0)$ by $(\So,\Sop,\deltao_0,\So_0)$. It follows that
\begin{align}
\fo(\So|\So_0,\deltao_0)&=-2\Psi^{(0)}_0(\So)\\
&+2\int_{\So_0}^{\So}\hspace{-3mm} \rd \Sop\fo(\Sop|\So_0,\deltao_0)\,\Psi^{(0)}(\So,\Sop),\notag
\end{align}
where
\begin{align}
\label{eq:fz_to_fo}
\fo(\So|\So_0,\deltao_0)=\fz(\Sz|\Sz_0,\deltaz_0)\,D(z)^2.
\end{align}
Therefore, the first-crossing distribution in the present-day density convention is the solution of the same Volterra equation, in which we replace the barrier $B(\Sz)$ by the $z$-dependent barrier $\Bz(\So)$ and use the variance extrapolated at $z=0$, up to a constant prefactor $D(z)^2$. In particular, we can obtain one function from the other by exchanging $B(\Sz)$ with $\Bz(\So)$ and including that prefactor. 
Furthermore,
\begin{align}
\fz(\Sz|\Sz_0,\deltaz_0)\,\rd \Sz &= \fz(\Sz|\Sz_0,\deltaz_0)\, D(z)^2\,\rd \So \notag\\
&=\fo(\So|\So_0,\deltao_0)\,\rd \So .
\end{align}
It follows that any observable that involves integrating the first-crossing distribution $f$ over its variance argument $S$ is a quantity that does not depend on the convention we use.

\subsection{Halo formation}
\label{app:halo_formation}

In this appendix, we revisit the results obtained by \citet{Lacey1993} and \citet{Zentner2007}.

We consider a halo at $z_1$ with variance $S_1^{(z_1)}$, and we want to find the statistics of its progenitors at $z_2>z_1$ with variance $S_2^{(z_2)}$. We use the present-day density convention. Therefore, we must consider the random walk of $\deltao(\So)$ between $S_1^{(0)}$ and $S_2^{(0)}>S_1^{(0)}$.  
The random walk crosses the barrier when $\deltao(\So)=B_{z_2}(\So)$ and starts at $\delta_1^{(0)}=\deltao(S_1^{(0)})=B_{z_1}(S_1^{(0)})$. 

In the convention at redshift $z_2$, the random walk crosses the barrier when $\delta^{(z_2)}(S^{(z_2)})=B(S^{(z_2)})$ and starts at $\delta_1^{(z_2)}=\delta^{(z_2)}(S_1^{(z_2)})= \frac{D(z_2)}{D(z_1)}\, B(S_1^{(z_1)})$. 
Then, 
\begin{align}
 f^{(0)}(S_2^{(0)}|S_1^{(0)},\delta_1^{(0)})=f^{(z_2)}(S_2^{(z_2)}|S_1^{(z_2)},\delta_1^{(z_2)})\,D(z_2)^2,
\end{align}
where, for $f^{(0)}$, the barrier is $B_{z_2}$.

\subsubsection{Halo mass function}
\label{app:halo_mass_function_progenitors}

We can then compute the average number\footnote{Here, we compute the number of haloes per unit mass, $\rd N/\rd M$, which is different from the number density per unit mass, $\rd n/\rd M$, that we computed in Section~\ref{subsec:physical_interpretation}.}  of haloes of mass $M_2$ at redshift $z_2$ that are incorporated into a
mass $M_1$ object at time $z_1$, per unit mass of $M_2$, as
\begin{align}
\frac{\rd N}{\rd M_2}(M_2,z_2|M_1,z_1) = \frac{M_1}{M_2}\, f^{(0)}(S_2^{(0)}|S_1^{(0)},\delta_1^{(0)})\,\bigg|\frac{\rd S_2^{(0)}}{\rd M_2}\bigg|.
\end{align}
We validate our implementation in \pycosmomf\ by reproducing figure~6 of \citet{Zentner2007} in Figure~\ref{fig:compare_halo_cmf}.

\begin{figure}
\centering
\includegraphics[width=0.49 \textwidth]{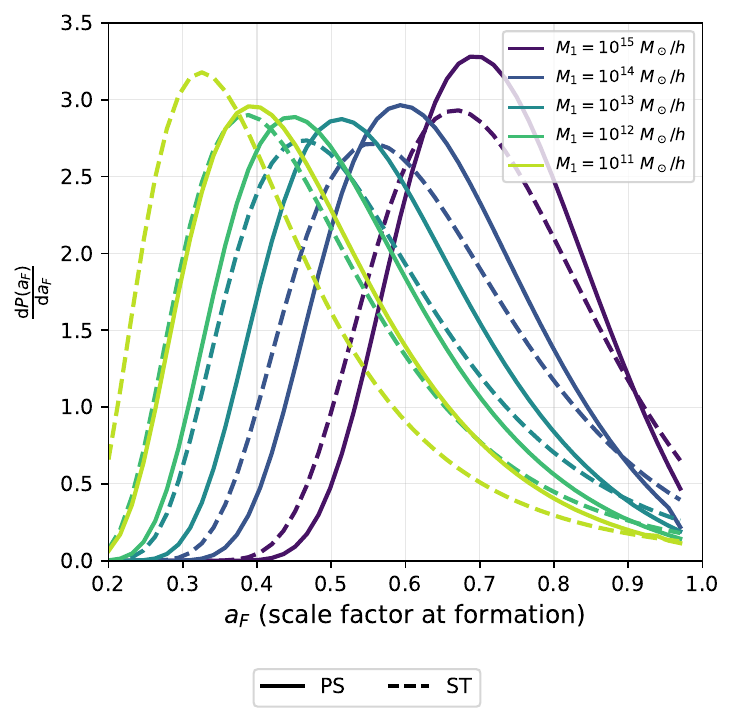}
\caption{Reproduction of figure~9 (right panel) of \citet{Zentner2007} using \pycosmomf. In addition to the original results for the PS barrier (solid lines), we include results for the ST barrier (dashed lines). 
}
\label{fig:compare_halo_formation_times}
\end{figure}

\begin{figure}
\centering
\includegraphics[width=0.49 \textwidth]{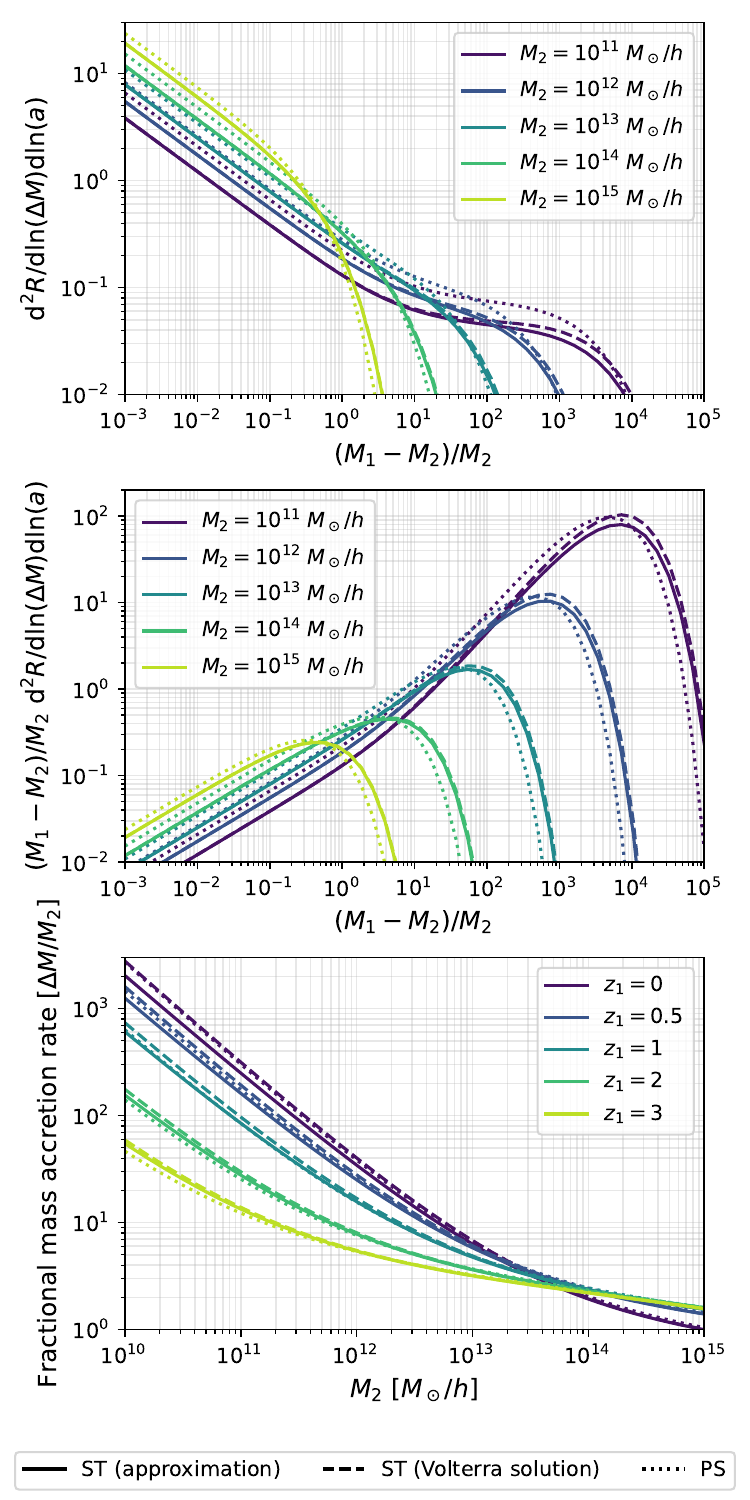}
\caption{Reproduction of figures~7 and~8 of \citet{Zentner2007} using \pycosmomf. In addition to the original results for the PS barrier (dotted lines), we include results for the exact Volterra solution for the ST barrier (dashed lines) and our prescription (equations~\ref{eq:d2R_ST} and~\ref{eq:T_div}, in solid lines). 
}
\label{fig:compare_accretion_rates}
\end{figure}

\subsubsection{Halo formation time}
\label{app:halo_formation_time}

We may also study the formation history of a halo of mass $M_1$ at redshift $z_1$. For example, we can compute the cumulative probability that it formed at a redshift higher than $z_2>z_1$,
\begin{align}
    \mathcal{P}(z_{\rm F}>z_2) = \int_{M_1/2}^{M_1} \rd M_2\, \frac{\rd N}{\rd M_2}(M_2,z_2|M_1,z_1),
\end{align}
as well as the probability density $\rd \mathcal{P}(z_{\rm F}>z_2)/\rd a_{\rm F}$, which we illustrate in Figure~\ref{fig:compare_halo_formation_times} as a test of \pycosmomf.

\subsubsection{Halo accretion rate}
\label{app:halo_accretion_rate}

Finally, we may compute the accretion rates of haloes by considering the change in mass over the change in redshift or scale factor. The instantaneous probability of transitioning forward in time from $S_2$  to $S_1$ at redshift $z_1$ can be expressed as
\begin{align}
\frac{\rd^2 R}{\rd z_1 \rd S_1^{(0)}} = \lim_{z_2 \rightarrow z_1}  \frac{f^{(0)}(S_2^{(0)}|S_1^{(0)},\delta_1^{(0)})}{z_2-z_1} \frac{f^{(0)}(S_1^{(0)}|0,0)}{f^{(0)}(S_2^{(0)}|0,0)},
\end{align}
where we used Bayes' rule to compute forward probability. A straightforward calculation then gives the instantaneous probability of transitioning forward in time from $M_2$ to $M_1$ at redshift $z_1$, per unit $\ln(a)$ as
\begin{align}
\frac{\rd^2 R}{\rd (\ln a) \rd (\ln \Delta M)} = \Delta M \, \bigg|\frac{\rd S_1^{(0)}}{\rd M_1}\bigg| \frac{1}{a_1} \frac{\rd^2 R}{\rd z_1 \rd S_1^{(0)}},
\end{align}
where $\Delta M = M_1 - M_2$ is the change in mass of the halo and $a_1$ is the scale factor at redshift $z_1$. The total mass accretion rate at redshift $z_1$, for a progenitor with mass $M_2$, is then given by
\begin{align}
\frac{\rd R}{\rd (\ln a)} = \int_{-\infty}^{\infty} \hspace{-3mm} \rd (\ln \Delta M) \, \Delta M \, \frac{\rd^2 R}{\rd (\ln a) \rd (\ln \Delta M)}.
\end{align}
Although the application of this formula is straightforward in the case of the Press--Schechter formalism, where
\begin{align}
 \frac{\rd^2 R}{\rd z_1 \rd S_1^{(0)}} &= \frac{\p_{z_1} B_{z_1}(S_1^{(0)})}{\sqrt{2\pi}} \frac{B_{z_1}(S_1^{(0)})}{B_{z_1}(S_2^{(0)})} \bigg(\frac{S_2^{(0)}}{S_1^{(0)} (S_2^{(0)}-S_1^{(0)})}\bigg)^{3/2}  \notag \\
 &\times \exp\bigg[-\frac{\big(S_2^{(0)} B_{z_1}(S_1^{(0)})-S_1^{(0)} B_{z_1}(S_2^{(0)})\big)^2}{2 S_1^{(0)} S_2^{(0)} (S_2^{(0)}-S_1^{(0)})}\bigg],
\end{align}
the case of the Sheth--Tormen barrier requires more careful handling. Indeed, applying the fitted formula for the ST conditional first-crossing distribution yields
\begin{align}
    \label{eq:d2R_ST}
 \frac{\rd^2 R}{\rd z_1 \rd S_1^{(0)}} &=\lim_{z_2 \rightarrow z_1} \frac{|\Tay^{(0)}(S_2^{(0)}|S_1^{(0)},\delta_1^{(0)})|}{\sqrt{2\pi}(z_2-z_1)} \frac{|\Tay^{(0)}(S_1^{(0)}|0,0)|}{|\Tay^{(0)}(S_2^{(0)}|0,0)|}\\
 & \times \bigg(\frac{S_2^{(0)}}{S_1^{(0)} (S_2^{(0)}-S_1^{(0)})}\bigg)^{3/2} 
 \hspace{-2mm} \exp\bigg[\!-\frac{\big(S_2^{(0)} B_{z_1}(S_1^{(0)})-S_1^{(0)} B_{z_2}(S_2^{(0)})\big)^2}{2 S_1^{(0)} S_2^{(0)} (S_2^{(0)}-S_1^{(0)})}\bigg],\notag
\end{align}
However, we have that
\begin{align}
    \label{eq:T_div}
\frac{|\Tay^{(0)}(S_2^{(0)}|S_1^{(0)},\delta_1^{(0)})|}{z_2-z_1}  
& = \underbrace{\frac{B_{z_2}(S_2^{(0)})-B_{z_2}(S_1^{(0)})}{z_2-z_1}}_{\text{divergent}} + \underbrace{\frac{B_{z_2}(S_1^{(0)})-B_{z_1}(S_1^{(0)})}{z_2-z_1}}_{\rightarrow \p_{z_1} B_{z_1}(S_1^{(0)})} \notag \\
 &+\underbrace{\sum_{n=1}^{5}\frac{(S_1^{(0)}-S_2^{(0)})^{n}}{n!}\,  \frac{\p^n_{S_2^{(0)}}B_{z_2}(S_2^{(0)})}{z_2-z_1}}_{\text{divergent}}.
\end{align}
This breakdown of the ST fit for small redshift steps $z_2-z_1 \rightarrow 0$ was already noted by \citet{Zhang2008}. 
The divergent terms are an artefact inherent to the approximation of the solution by a Taylor expansion around $S_2^{(0)}$.  The Press--Schechter case corresponds to the leading-order term, which does not suffer from these divergences. One can also observe that summing the Taylor series to any higher finite orders does not resolve the issue, as the divergences persist. It is therefore necessary to consider alternative approaches, such as the Volterra solution, which do not suffer from these divergences. 
Still, we find that replacing the term of equation~\eqref{eq:T_div} with its finite part, i.e., the part that remains finite in the limit $z_2 \rightarrow z_1$, yields results close to the Volterra solution, and can therefore be used as an approximation in practical calculations (see Figure~\ref{fig:compare_accretion_rates}). This part is also the result of summing the Taylor series to all orders before taking the limit $z_2 \rightarrow z_1$, which effectively removes the divergent contributions and retains only the physically meaningful finite terms.

\section{Fitted mass function models}
\label{app:fitted_mass_functions}

\subsection{The Barkana--Loeb approximation}
\label{app:barkana_loeb}

\citet{Barkana_2004} approximate the conditional probability of first crossing as 
\begin{align}
    f(S|S_0,\delta_0) &= f_{\rm EPS}(S|S_0,\delta_0) \frac{f_{\rm ST}(S)}{f_{\rm PS}(S)}.
\end{align}

\subsection{The Warren model}
\label{app:warren}

The unconditional probability of first crossing\footnote{
In this paper, we used the convention $f(S)=\rd F/\rd S$ for the definition of $f(S)$. However, \citet{Warren_2006,Pillepich2010,Ishiyama2015} use the convention: $f(\sigma)=(M/\overline{\rho}) \rd n/\rd (\ln \sigma^{-1})$. These two conventions are briefly mentioned in \citet{Rubi_o_Mart_n_2008}.} can be approximated as \citep{Warren_2006,Pillepich2010,Ishiyama2015}:
\begin{align}
    f(S) = \frac{A}{2S} \bigg[\bigg(\frac{B}{\sigma}\bigg)^C+1\bigg]\exp\bigg[-\frac{D}{S}\bigg],
\end{align}
where the parameters are given in Table~\ref{tab:warren_params}. \pycosmomf\ uses the values from \citet{Warren_2006} by default. We compare the calculation from \pycosmomf\ to \texttt{hmf} in Figure~\ref{fig:hmf_fitted} (top three panels)  for the three models given in Table~\ref{tab:warren_params}. 
\begin{table}
    \centering
    \caption{Best-fitting parameters of the Warren model.}
    \label{tab:warren_params}
    \begin{tabular}{|l||c|c|c|c|}
        \hline
        Reference & $A$ & $B$ & $C$ & $D$ \\
        \hline
        \citet{Warren_2006}  & 0.184 & 2.325 & 1.625 & 1.198 \\
        \citet{Pillepich2010} & 0.228 & 1.803 & 1.868 & 1.227 \\
        \citet{Ishiyama2015}  & 0.193 & 2.184 & 1.550 & 1.186 \\
        \hline
    \end{tabular}
    \par\smallskip
    \begin{minipage}{\linewidth}
        \footnotesize
        \textit{Note.} \citet{Warren_2006} and \citet{Pillepich2010} give their fit as
        $f(\sigma)=\tilde{A}(\sigma^{-\tilde{a}}+\tilde{b})\exp(-\tilde{c}/\sigma^{2})$.
        We converted their parameters with $A=\tilde{A}\tilde{b}$, $B=\tilde{b}^{-1/\tilde{a}}$,
        $C=\tilde{a}$ and $D=\tilde{c}$. 
        \citet{Ishiyama2015} give their parameters directly in our notation.
    \end{minipage}
\end{table}
We can then compute the unconditional mass fraction \citep{Rubi_o_Mart_n_2008}
\begin{align}
    F(S)=\int_0^S \hspace{-3mm}\rd S'f(S')=\frac{A}{2} \bigg[\bigg(\frac{B^2}{D}\bigg)^{C/2}\Gamma\bigg(\frac{C}{2},\frac{D}{S}\bigg)+ \,\Gamma\bigg(0,\frac{D}{S}\bigg)\bigg],
\end{align}
which diverges logarithmically when $S\rightarrow \infty$.

\subsection{The Jenkins model} 
\label{app:jenkins}

\citet{Jenkins2001} approximate the unconditional probability of first crossing as:
\begin{align}
f(S) = \frac{A}{2S} \exp(-|b + \ln\sigma^{-1}|^c),
\end{align}
where $A=0.315$, $b=0.61$ and $c=3.8$. We compare the calculation from \pycosmomf\ to \texttt{hmf} in Figure~\ref{fig:hmf_fitted} (last-to-bottom panel).  The unconditional mass fraction then reads 
\begin{align}
    F(S)=\frac{A\,\Gamma(1/c)}{c}  \bigg[1-\frac{\sgn(w)\, \gamma(1/c,|w|^c)}{\Gamma(1/c)}\bigg],
\end{align}
where $\gamma(s,x)$ is the lower incomplete gamma function
\begin{align}
    \gamma(s,x)=\int_0^x\hspace{-2mm}\rd t\,e^{-t}t^{s-1},
\end{align}
and $w=b+\ln\sigma^{-1}$.  
If we assume that $F(S)\rightarrow 1$ when $S\rightarrow \infty$, then we have
\begin{align}
    A = \frac{c}{2\Gamma(1/c)},
 \end{align}
which would compute to $A=0.553$ for this set of parameters. \texttt{hmf} sets this model as unnormalized by default, so that $A$ can be fitted to simulations.

\subsection{The Peacock model}
\label{app:peacock}

\begin{figure}
\centering
\includegraphics[width=0.49 \textwidth]{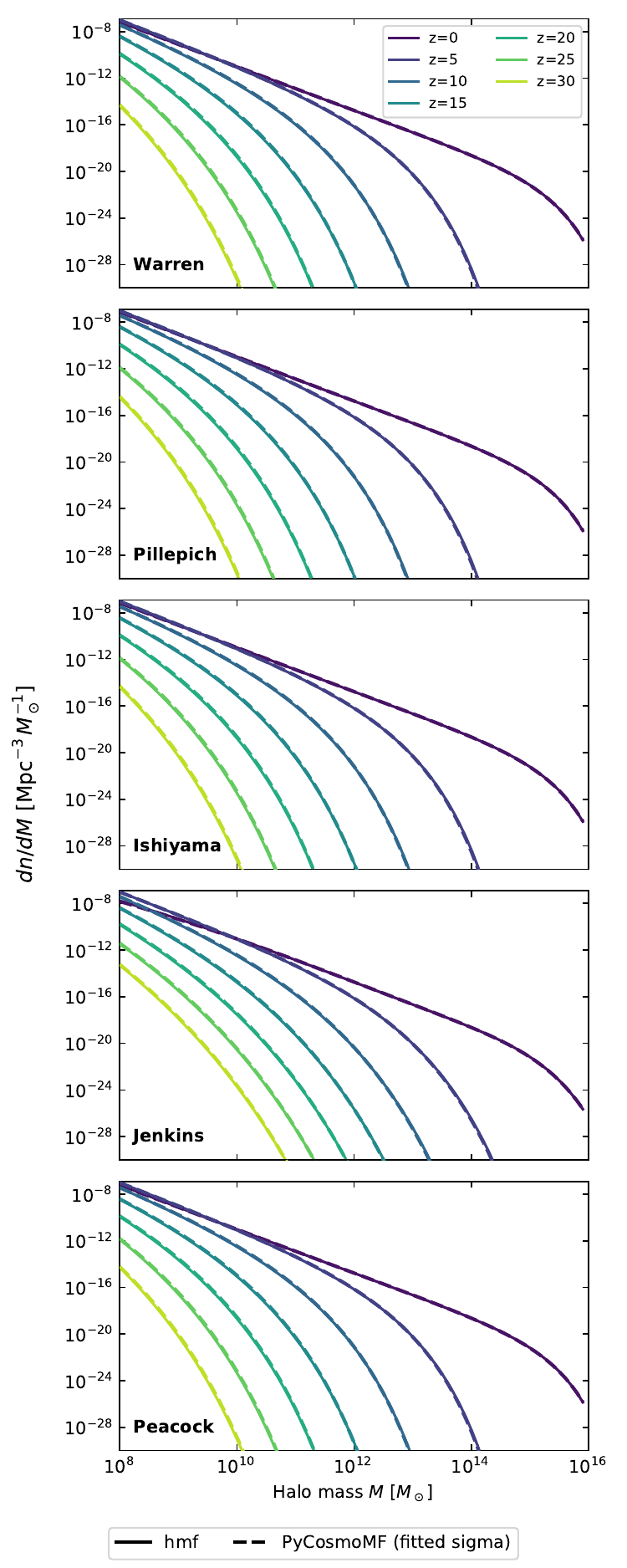}
\caption{Same as Figures~\ref{fig:hmf_st} and~\ref{fig:hmf_ps}, in the case of the three Warren models (Appendix~\ref{app:warren}), the Jenkins model (Appendix~\ref{app:jenkins}) and the Peacock model (Appendix~\ref{app:peacock}).
}
\label{fig:hmf_fitted}
\end{figure}

\citet{Peacock2007} proposed a model for the unconditional collapsed mass fraction, which reads
\begin{align}
F(S)=\frac{1}{1 + a \nu^b} \exp(-c \nu^2),
\end{align}
where $\nu=\delta_{\rm c}/\sigma$, $a=1.529$, $b=0.704$ and $c=0.412$. The unconditional probability of first crossing then reads
\begin{align}
f(S) = \frac{\nu}{2S}\frac{ 2 c (1+a \nu^{b}) \nu +a b \nu^{b-1}}{(1+a \nu^{b})^2} \exp(-c \nu^2).
\end{align}
We compare the calculation from \pycosmomf\ to \texttt{hmf} in Figure~\ref{fig:hmf_fitted} (bottom panel). 
 
\end{document}